# Thermal coupling trades amplitude for spatial information in a multi-task $VO_2$ neuristor array

Mandana Roosta[a], Seyed Majid Mohseni[a,*], Sheng Jiang[c], Yaowen Liu[b], Milad Jalali[b,*]

[a]School of Physics, Shahid Beheshti University, Tehran 1983969411, Iran

[b]School of Physics Science and Engineering, Tongji University, Shanghai 200092, China

[c]School of Microelectronics, South China University of Technology, Guangzhou 511442, China

[*]Corresponding authors: m-mohseni@sbu.ac.ir (M. Mohseni), miladj@tongji.edu.cn (M. Jalali)

## Abstract

Arrays of coupled relaxation oscillators respond collectively, and this response can be used for computation. In reservoir computing, only linear readouts are trained, so one array can serve several tasks at once. How a physical parameter divides performance between such tasks has, to our knowledge, not been studied in arrays of phase-transition devices. We study this in a simulated $28 \times 28$ array of vanadium dioxide ($VO_2$) thermal neuristors coupled only through substrate heat flow. Three linear readouts classify the digit, parity and color of MNIST digits in ten random colors from the same 15,680 analog current features. Without noise, removing the thermal coupling raises the color accuracy by 15 points with a ridge readout and by 6 points with a logistic readout, while digit and parity accuracies fall by 3–5 points. With coupling, the effective dimension drops sixfold, and switching spreads as a front reaching about 25 times farther than heat conduction. In a chain of neuristors, this front crosses devices biased below their own switching threshold, fails below a bias that decreases with the coupling strength $c$, and takes a time per device that scales approximately as $c^{-1/2}$. At the default coupling, the array beats a linearly blurred input of similar parity accuracy on both digit and color. The trade-off persists under device-to-device variation and on a second handwritten dataset. Color information appears before any switching, and the noise sensitivity of the published model comes mainly from its hysteresis rule. The coupling can thus be chosen for the tasks an array serves.

**Keywords:** Reservoir computing; Vanadium dioxide; Thermal neuristor; Coupled oscillators; Excitable media; Collective dynamics

## 1 Introduction

The electricity demand of AI data centers is growing fast [1], and in conventional digital hardware, moving data between memory and processing costs much time and energy [2]. Neuromorphic computing takes the brain as a model and aims at hardware that computes more efficiently [3]. In physical computing, the intrinsic dynamics of a material or device carry out part of the computation [4]; this is attractive close to sensors, where data must be processed with short delay and little energy [5].

Reservoir computing (RC) suits physical computing well; the echo state network is one of its original forms [6]. In RC, a fixed dynamical system, the reservoir, maps the input into a high-dimensional state, and only a linear readout is trained [7, 8]. A physical system can therefore serve as the reservoir if its response is nonlinear, high-dimensional and reproducible and has a fading memory of past inputs [9, 10], as in photonic [11], spintronic [12, 13], memristive [14–16] and mechanical [17] reservoirs. Networks of coupled nonlinear oscillators are a natural class of such systems: their synchronization and collective dynamics can themselves carry out computation [18, 19], and relaxation oscillators built from insulator–metal-transition devices are one realization [20]. This work asks how the collective dynamics of such an array shapes the information that its readouts can use.

Because each readout is trained independently, one reservoir can serve several tasks at once [21]. In physical reservoirs, multi-task operation has mostly used a separate input channel for each task, such as wavelength channels [22, 23], longitudinal laser modes [24], polarization modes [25], different datasets [26] or sequentially injected inputs in a quantum reservoir [27]. Two tasks have also been read from the same response to the same input, in a photonic reservoir that recognized both the spoken digit and the speaker [28] and in a gate-based quantum reservoir [29]. Tasks that share one response also share the physical properties of the reservoir, but they can require different properties: reservoirs trade memory against nonlinearity [30], and a magnetic reservoir had to be reconfigured between its phases to suit each task [12]. How a physical parameter of a reservoir divides its performance between simultaneous tasks has received little attention.

Among materials with an insulator–metal transition, vanadium dioxide ($VO_2$) is an attractive building block: its resistance changes by orders of magnitude near 340 K, close to room temperature, and this strongly nonlinear response can emulate neurons [31]. In a device under bias, the transition is triggered mainly by Joule heating [32–34]. Mott neuristors fire all-or-nothing spikes [34], and $VO_2$ neurons reproduce most known neuronal firing patterns [35, 36]. $NbO_2$ Mott devices produce chaotic oscillations that aid analog computing [37], and closely spaced $VO_2$ oscillators can couple through heat [38]. A single $VO_2$ device has also served as a reservoir, for heartbeat classification [39].

$VO_2$ thermal neuristors bring these elements together in an array. Each neuristor is a $VO_2$ device in a resistor–capacitor circuit that fires current spikes; neighboring neuristors are electrically isolated and interact only through heat flow in the shared substrate [40, 41]. The range of this thermal coupling depends on the size of the devices, from about half a micrometer to tens of micrometers [42]. Zhang et al. simulated large arrays of thermal neuristors, with a device model and thermal interaction based on experiments, and used them as reservoirs for image recognition and for time-series prediction [43]. Each task was solved on its own, and the reservoir output was read as binary spike events. This leaves two questions open. First, the thermal dynamics of a Mott device already integrate its input below the firing threshold [32, 44], but a spike readout discards this sub-threshold response. Second, the thermal coupling links neighboring devices, so it may help some tasks and hurt others when several tasks share one response.

Noise limits the accuracy of analog hardware neural networks [45] and degrades physical reservoirs unless it is compensated [46]. In $VO_2$ devices the switching itself is stochastic: the threshold voltage varies from cycle to cycle [47]. A simulation can include such noise as a stochastic term, but the accuracy of a stochastic solver depends on its time step [48]. For a reservoir that relies on a switching threshold, it is therefore unclear which device parameters set its robustness to noise, and whether a noise threshold found in simulation reflects the device, the model or the solver.

In this work, we use the simulated $VO_2$ thermal-neuristor array of Zhang et al. [43] as a reservoir for three simultaneous tasks on Colored MNIST, a colored variant of MNIST [49]: the digit, its parity and its color. Instead of binary spike events, we read the current of each neuristor in 20 time bins, and three independent linear readouts are trained on the same 15,680 features. The input is static, and the array is reset before each image. In this setting, the image tasks do not use memory: the array computes a fixed nonlinear map of the image, close to an extreme learning machine [50] or a network with random weights [51], and the time bins sample its transient response. The array itself is a reservoir in the sense of [43], which also used it for time-series prediction, and we measure its fading memory directly with a time-varying input (Appendix C).

Because all tasks read the same strongly nonlinear response, a change in accuracy may come from the device, the coupling, the readout or the numerical solver. We separate these causes with controlled comparisons: we vary one parameter at a time and keep the heat loss to the substrate fixed when the coupling changes, compare the array with baselines of the same dimension and locality, use two different readouts, and test whether the noise results depend on the time step. A baseline that blurs the input before a per-pixel nonlinearity asks whether the coupling does more than mix neighboring pixels linearly.

Our main results are the following. (1) From the same 15,680 current features, three linear readouts classify the digit, its parity and its color, and the thermal coupling divides performance between them. Removing the coupling raises the color accuracy by about 15 points with a ridge readout and 6 points with a logistic readout, but costs 3–5 points on the digit and parity. With coupling, the states of the array become more collective, with a sixfold lower effective dimension, and switching spreads from the digit strokes as a front that reaches much farther than heat conduction alone. In a chain of neuristors, the front also crosses devices biased below their own switching threshold, fails below a bias that decreases with the coupling, and its time per device scales approximately as $c^{-1/2}$; in the array, its reach is set by the self-switching of the background, not by a failure of propagation. At the default coupling, the array also beats a linearly blurred input of similar parity accuracy on both digit and color, and the trade-off persists under device-to-device variation. (2) Color information appears through Joule heating before any neuristor switches, and most of the remaining color errors (82%) fall on two pairs of colors whose input voltages differ by only 9.35 mV. (3) In the published model, noise stops the devices from switching mainly because of the reversal rule of the hysteresis model; a small dead band in this rule restores switching at all noise levels we tested. Without a reset, the array also has a short fading memory, set by the coupling and the capacitance (Appendix C).

Section 2 describes the task, the model and the control experiments. Section 3 presents the results in the order above: multi-task performance (section 3.1), the timing of task information (section 3.2), color errors (section 3.3), the coupling trade-off (section 3.4), collective switching and stability (section 3.5) and noise (section 3.6). Section 4 discusses them, and section 5 concludes. Appendix C reports the fading memory of the array without a reset, and Appendix D its energy use.

# 2 Methods

## 2.1 Task and dataset

To demonstrate simultaneous multi-task operation, we designed a dataset, which we call Colored MNIST, a colored variant of the MNIST dataset [49]. It should not be confused with a different benchmark of the same name used in studies of out-of-distribution generalization. In this dataset, every image carries three labels: the digit (10 classes), its parity, even or odd (2 classes), and the color (10 classes). All three labels are read out simultaneously from one shared set of reservoir features (Fig. 1(a)). The same construction is applied to a second set of handwritten images, Kuzushiji-MNIST, in a control experiment (section 2.6).

The three tasks were chosen because they need different properties of the response. The digit and its parity depend on the spatial shape of the image, whereas the color depends only on the input amplitude (section 2.2). Because the color is drawn independently of the digit, the two kinds of information can be measured separately in one response, and a change of the array that favors one kind shows up directly in the accuracies. Parity is a function of the digit, but each readout is trained on the features alone, so parity tests a coarser grouping of the same spatial information.

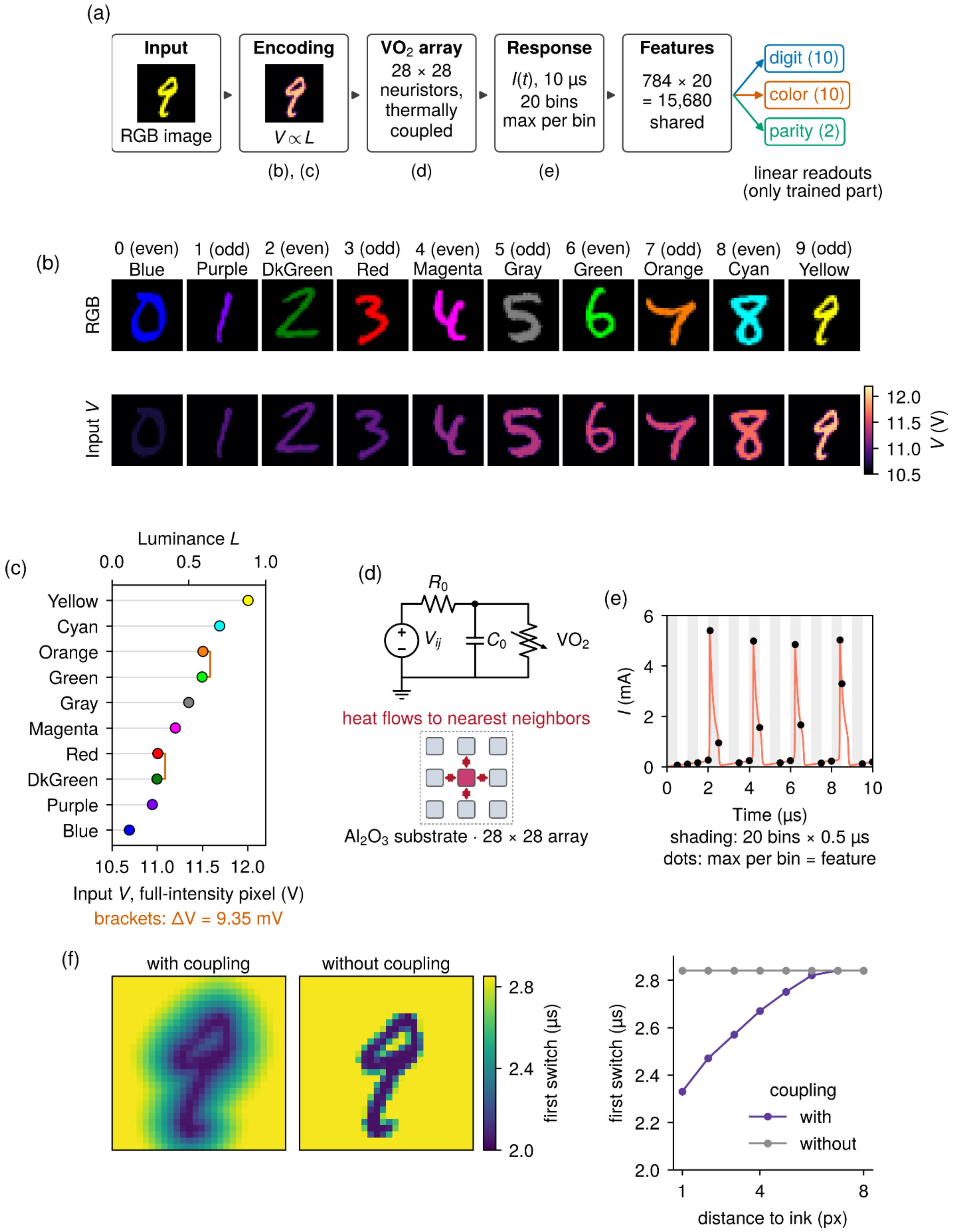

**Figure 1.** Task, input encoding, device model and feature extraction. (a) Each colored image is encoded as one input voltage per pixel and applied to a simulated 28 × 28 array of thermally coupled $VO_2$ neuristors. The current of each neuristor gives 20 features, and the 15,680 features are shared by three independent linear readouts for the digit, color and parity; only the readouts are trained. (b) Ten test images, one per digit, with the ten colors in order of luminance. Top: RGB image. Bottom: input voltage, $V = 10.5\text{ V} + 1.7\text{ V} \cdot L \cdot p$ (equation (1)); color enters the array only through the luminance $L$. (c) Input voltage of a full-intensity pixel for each color, and its luminance; brackets mark the two pairs separated by 9.35 mV. (d) Circuit of one neuristor ($R_0 = 12\text{ k}\Omega$, $C_0 = 145.35\text{ pF}$) and a section of the array; devices interact only through heat flow in the $Al_2O_3$ substrate [43]. (e) Current through the device of one ink pixel ($V = 12.01\text{ V}$, $\sigma = 0$); the maximum current in each of 20 bins of 0.5 µs is one feature. (f) Switching front in test image 78 ($c = 0.02$, $\sigma = 0$): time of the first switch of each neuristor with and without coupling, and its median over background pixels against the distance to the nearest ink pixel. Without coupling, all background pixels switch at 2.84 µs.

The MNIST dataset contains 60,000 training and 10,000 test grayscale images of 28 × 28 pixels. We scaled the gray level $g$ of each pixel to an intensity $p = g/255 \in [0, 1]$. Each image was assigned one of the ten colors of Table 1, drawn uniformly at random and independently of the digit label. The colors were drawn once, with a fixed random seed, and all results use this single assignment. A pixel of intensity $p$ in an image of color $(R, G, B)$ has the RGB value $p \cdot (R, G, B)$ (Fig. 1(b)). To check the independence of digit and color, we applied a chi-square test, which did not reject independence (training set: $\chi^2(81) = 81.5$, $P = 0.46$; test set: $\chi^2(81) = 84.1$, $P = 0.38$).

**Table 1.** Color palette. L is the relative luminance (dimensionless, between 0 and 1), and V is the input voltage of a full-intensity pixel (equation (1)). Colors are ordered by luminance.

| Color | (R, G, B) | L | V (V) |
| --- | --- | --- | --- |
| Blue | (0, 0, 1) | 0.1140 | 10.694 |
| Purple | (0.5, 0, 1) | 0.2635 | 10.948 |
| DkGreen | (0, 0.5, 0) | 0.2935 | 10.999 |
| Red | (1, 0, 0) | 0.2990 | 11.008 |
| Magenta | (1, 0, 1) | 0.4130 | 11.202 |
| Gray | (0.5, 0.5, 0.5) | 0.5000 | 11.350 |
| Green | (0, 1, 0) | 0.5870 | 11.498 |
| Orange | (1, 0.5, 0) | 0.5925 | 11.507 |
| Cyan | (0, 1, 1) | 0.7010 | 11.692 |

| Color | (R, G, B) | L | V (V) |
| --- | --- | --- | --- |
| Yellow | (1, 1, 0) | 0.8860 | 12.006 |

### 2.2 Input encoding

Each pixel $(i, j)$ of an image drives one neuristor of the $28 \times 28$ array (section 2.3) with a constant input voltage

$$V_{ij} = V_{min} + (V_{max} - V_{min}) L p_{ij}, (1)$$

where $V_{min} = 10.5$ V, $V_{max} = 12.2$ V, $p_{ij}$ is the pixel intensity, and $L = 0.299 R + 0.587 G + 0.114 B$ is the luminance of the image color (Table 1). This voltage range is the one that gave the best MNIST classification accuracy for this neuristor model [43]. Background pixels ($p = 0$) receive $V_{min}$; we call the pixels with $p > 0$ ink pixels. Full-intensity pixels receive a voltage between 10.69 V (Blue) and 12.01 V (Yellow). The voltage is held constant throughout the simulated response (10 μs).

Color enters the array only through the luminance $L$: the three RGB components of each pixel are reduced to a single scalar, and hue itself is not encoded. This reduction is needed because each neuristor has a single input; we use the standard luma weights of ITU-R BT.601. It also makes the color task a pure test of how well the features resolve the input amplitude, independent of the spatial shape of the digit. Two pairs of colors have nearly equal luminance: Red and DkGreen ($L = 0.2990$ and $0.2935$), and Green and Orange ($L = 0.5870$ and $0.5925$). At full intensity, the voltages within each pair differ by only 9.35 mV (Fig. 1(c)). All other color pairs are at least 51 mV apart at full intensity (smallest gap: Purple and DkGreen). In the test set, 89.8% of the images contain a pixel with p = 1, and all others a pixel with p = 254/255. A fixed rule that assigns the color whose full-intensity voltage is closest to the largest input voltage of the image classifies all 10,000 test images correctly. The color information is fully present in the input. The task tests whether a feature set presents this information in a form that a linear readout can use.

### 2.3 Thermal-neuristor array model

In words, the input voltage charges the capacitor $C_0$ through the load resistor $R_0$, and the small current through the insulating $VO_2$ device heats it, which lowers its resistance and raises the current further. When the device reaches the transition, it becomes metallic, the capacitor discharges through it as a current spike, and the device cools back to the insulating state; with a high enough input, this cycle repeats, and a higher input makes the device fire earlier. Part of the heat of each device flows through the substrate to its four neighbors, and this thermal coupling is the only interaction in the array. Equations (2)–(4) describe these steps.

Our reservoir is a simulated $28 \times 28$ array of vanadium dioxide ($VO_2$) thermal neuristors [40, 43]. Each neuristor (Fig. 1(d)) consists of a $VO_2$ device with temperature-dependent resistance $R(T)$ in parallel with a capacitor $C_0$; both are connected to the input voltage $V_{ij}$ through a load resistor $R_0$ [40, 43]. The voltage $V$ across the device obeys [40, 43]

$$C_0 \frac{dV}{dt} = \frac{V_{ij} - V}{R_0} - \frac{V}{R(T)}, (2)$$

and the device current $I = V/R(T)$ is the output of each neuristor. The neuristors in this array are electrically isolated but thermally coupled through the substrate [40, 41, 43]. The device temperature $T_{ij}$, which changes through heat flow, obeys [40, 43]

$$f \frac{dT_{ij}}{dt} = \frac{1}{C_{th}} \left[ I_{ij}^2 R(T_{ij}) - S_{env}(T_{ij} - T_{base}) + S_{couple} \sum_{kl} (T_{kl} - T_{ij}) \right] + \sigma \xi_{ij}(t). (3)$$

Here $V_{\mathrm{ij}}$ is the input voltage of neuristor $(i, j)$, $V$ the voltage across its capacitor (the index $(i, j)$ of $V$ is omitted for brevity), $T_{\mathrm{ij}}$ its temperature, $I_{\mathrm{ij}} = V/R(T_{\mathrm{ij}})$ the current through its $VO_2$ device, $C_{\mathrm{th}}$ its thermal capacitance, $S_{\mathrm{env}}$ the thermal conductance to the substrate at temperature $T_{\mathrm{base}}$, $S_{\mathrm{couple}}$ the thermal conductance to each of its four nearest neighbors $(k, l)$, and $\xi_{\mathrm{ij}}(t)$ Gaussian white noise of unit variance, independent for each device. Parameter values are listed in Table 2, with $f = 0.15$ the relative thermal capacitance of [43], $S_{couple} = c\,S_{th}$, and $S_{env} = 0.92\,S_{th}$ held fixed in all simulations (section 2.6); this is the value $S_{th}(1 - 4c)$ used in the published code of [43] at the default $c = 0.02$. All parameter values are taken from this code; the value of $S_{\mathrm{env}}$ differs from the 0.201 mW $K^{-1}$ listed in Table I of [43]. The noise term is defined below. Neuristors at the array edges exchange heat only with their existing neighbors (zero-flux boundary). Two time scales set the dynamics of a neuristor. The thermal time constant $f\,C_{\mathrm{th}}/S_{\mathrm{env}}$ is about 40 ns, whereas the electrical charging time $\tau_{\mathrm{el}} = C_0(R_0 \| R_{\mathrm{ins}})$ is about 1.4 μs (section 2.6). The temperature therefore follows the electrical state almost at once, and each neuristor is a slow–fast relaxation oscillator whose charging time sets the time to the first switch.

The device resistance follows the hysteresis model of $VO_2$ [52]:

$$R(T) = R_a \exp\left(\frac{E_a}{T}\right) F(T) + R_m. (4)$$

$F(T)$ is the insulating (semiconducting) fraction. $F$ follows the major heating or cooling branch or, after the temperature reverses direction at a temperature $T_r$, a minor loop; the full expressions are given in [40, 52], and the resulting loop is shown in Fig. A.1.

Equations (2) and (3) were integrated with the explicit Euler method with a fixed time step $\Delta t = 10$ ns over $t_{\mathrm{max}} = 10$ μs (1000 steps), as in the code of [43]. In this code, the noise term $\sigma\xi$ is added to $\mathrm{d}T/\mathrm{d}t$, where $\xi$ is a standard Gaussian number drawn independently for each device and step. The temperature kick per step has a standard deviation of $\sigma\Delta t/f$ (0.013 K at the default $\sigma = 2 \times 10^{-4}$ K $\mathrm{ns}^{-1}$ and $\Delta t = 10$ ns). At fixed $\Delta t$, this is the Euler–Maruyama scheme [48] with noise strength $\sigma\sqrt{\Delta t}$. In continuous time, this corresponds to the Itô equation $\mathrm{d}T_{\mathrm{ij}} = (f\,C_{\mathrm{th}})^{-1}[\ldots]\,\mathrm{d}t + \tilde{\sigma}\,\mathrm{d}W_{\mathrm{ij}}$, with the bracket of equation (3), independent Wiener processes $W_{\mathrm{ij}}$ and $\tilde{\sigma} = \sigma(10\ \mathrm{ns})^{1/2}/f \approx 1.3 \times 10^2$ K $\mathrm{s}^{-1/2}$ at the default $\sigma$. When $\Delta t$ is changed, we rescale $\sigma$ by $\sqrt{(10\ \mathrm{ns}/\Delta t)}$, so that the noise power per unit time stays fixed (section 2.6). Each simulation starts from $V = 0$ and $T = T_{base}$, and the hysteresis state is reset before every image. No information is carried from one image to the next.

The 10-μs simulation is divided into 20 bins of 500 ns, and the maximum current in each bin is taken as one feature (Fig. 1(e)). Each image is represented by $784 \times 20 = 15,680$ features, shared by the three readouts.

We did not tune the operating point of the reservoir. The input-voltage range (10.5–12.2 V), the relative thermal capacitance $f = 0.15$, the coupling $c = 0.02$, the time step, the 10-μs duration with 20 bins of 500 ns, and the default noise strength are taken from [43]. There, the voltage range and $f$ were chosen by a grid search on grayscale MNIST with a different readout: one binary spike value per bin, read by a softmax layer. Three choices are our own and were not tuned: we read the maximum current in each bin instead of a spike value, we encode the color through the luminance (section 2.2), and we use the noise-free case as the main setting. Only the readouts (section 2.4) and the hyperparameters of the baselines (section 2.5) were tuned on validation data. The operating point may therefore not be the best one for the three tasks studied here.

**Table 2.** Symbols and model parameters. Parameter values are taken from the published code of [43]; device parameters were fitted to experimental data in [40, 43].

| Quantity | Symbol | Value |
| --- | --- | --- |
| Pixel intensity | $p_{ij}$ | 0–1 |
| Luminance of the image color | $L$ | 0.114–0.886 (Table 1) |
| Input-voltage range | $V_{min}$, $V_{max}$ | 10.5 V, 12.2 V |
| Input voltage of neuristor $(i, j)$ | $V_{ij}$ | equation (1) |
| Capacitor (device) voltage | $V$ | variable |
| Device temperature | $T_{ij}$ | variable |
| Device resistance | $R(T)$ | equation (4) |
| Insulating fraction | $F(T)$ | 0–1 |
| Device current (output) | $I = V/R(T)$ | variable |
| Load resistance | $R_0$ | 12 kΩ |
| Capacitance | $C_0$ | 145.35 pF |
| Thermal capacitance | $C_{th}$ | 49.63 pJ $K^{-1}$ |
| Relative thermal capacitance | $f$ | 0.15 |
| Thermal conductance | $S_{th}$ | 0.2056 mW $K^{-1}$ |
| Coupling strength | $c$ | 0.02 |
| Substrate temperature | $T_{base}$ | 325 K |
| Resistance prefactor | $R_a$ | 5.36 mΩ |
| Activation temperature | $E_a$ | 5220 K |
| Metallic resistance | $R_m$ | 1.29 kΩ |
| Transition temperature | $T_c$ | 332.8 K |

| Quantity | Symbol | Value |
| --- | --- | --- |
| Transition width | $w$ | 7.19 K |
| Hysteresis parameters | $\beta$, $\gamma$ | 0.253, 0.956 |
| Heat loss to the substrate | $S_{\text{env}}$ | $0.92\ S_{\text{th}}$ |
| Conductance to each neighbor | $S_{\text{couple}}$ | $c\ S_{\text{th}}$ |
| Noise strength | $\sigma$ | 0 (main setting); $2 \times 10^{-4}$ K $\text{ns}^{-1}$ (default of [43]) |
| Time step | $\Delta t$ | 10 ns |
| Simulated time | $t_{\text{max}}$ | 10 μs |

### 2.4 Readouts

In reservoir computing, the reservoir is fixed and only the output layer is trained [7]. Each task has a linear readout, trained by ridge regression [7, 8] on the extracted features. The features were standardized with the mean and standard deviation of the fitting images, and features that are constant over these images (standard deviation below $10^{-6}$) were set to zero. The targets are one-hot vectors with entries ±1, and the predicted class is the output with the largest value. The regularization strength $\alpha$ (between $10^{-6}$ and $10^{6}$, in half-decade steps) was selected separately for each task on a validation set, and the readout was then refitted on all training images. Readouts restricted to time windows were trained in the same way. In the main protocol, 50,000 of the 60,000 training images were used for fitting and 10,000 for validation. In the reduced protocol, used for most of the control experiments (section 2.6), the first 20,000 training images were used, 4,000 of them for validation. Both protocols were evaluated on the full 10,000-image test set, which was never used for model selection. With 10,000 test images, the 95% confidence interval of an accuracy is at most ±1.0 percentage point (Wilson interval), and that of a difference between two conditions is at most about ±1.4 points. Because all conditions share the same test images, this interval, which treats the two accuracies as independent, is wider than a paired one.

The ridge readout minimizes a squared error and may therefore miss color information that is present in the features. To test this, we also read out the color with multinomial logistic regression [53] (scikit-learn [54], main protocol). This readout is also linear, but it is trained on the classification likelihood. The inverse regularization strength (parameter $C$ of scikit-learn) was chosen on the same validation set, from grids that extend at least one decade below and above the selected value ($10^{-4}$ to 1 for the raw input and $10^{-3}$ to 1 for the array features and the per-pixel sigmoids).

### 2.5 Baselines

To separate the contribution of the reservoir dynamics from that of the readout and of the feature dimension, we compared the reservoir with three feature sets, all read out with the same ridge readout (section 2.4). (i) Raw input: the 784 input voltages. (ii) Random features: 15,680 tanh features, as in neural networks with random weights [51]. The input voltages, standardized per pixel, are projected to the dimension of the reservoir by a random Gaussian matrix (standard deviation $g/\sqrt{784}$), shifted by a random Gaussian bias (standard deviation $s$) and passed through tanh. For a static input, such features play the role of a software random reservoir, such as an echo state network [6] driven by a constant input. (iii) Per-pixel sigmoids: 15,680 features, 20 per pixel, of the form $1/[1 + \exp(-(V - \theta)/w)]$. This baseline has the same locality (each feature depends on a single pixel) and the same dimension as the reservoir, but no dynamics and no coupling.

The main hyperparameters of the two baselines were selected on the same validation split as the readouts, with one configuration shared by the three tasks (Appendix B). The random features were repeated with five random seeds; the per-pixel sigmoids have no random element.

A linear-blur baseline tests whether local linear mixing of the input reproduces the effect of the coupling. The input voltages of each image are smoothed with a Gaussian kernel of width $\sigma_b$ = 0, 0.15, 0.3, 0.5, 1, 1.5, 2, 3 or 4 pixels (zero-flux boundaries) and then expanded by 20 sigmoids per pixel, with thresholds at quantiles of the smoothed ink voltages and a width selected on validation for each $\sigma_b$ from 2.5, 10 and 42.5 mV, values from the grid of Appendix B.

The analog features were also compared with the binary spike features of [43], obtained from the same simulations: a spike is a local maximum of the device current above 1 mA, and each 500-ns bin is 1 if it contains a spike and 0 otherwise. Counting every local maximum as a spike changes the accuracies by at most 0.3 percentage points.

The raw input and the per-pixel sigmoids were also read out with the logistic readout. To measure how much of the color accuracy is a plain amplitude readout, we also used three amplitude features of the input: the largest input voltage, a histogram of the voltages of the ink pixels (400 bins of 4.25 mV), and the 20 largest input voltages. They were read out with the ridge and the logistic readout, in the main protocol.

## 2.6 Control experiments

Table 3 summarizes the simulation protocols used in this work.

**Table 3.** Simulation protocols. All protocols use the 10,000-image test set or a part of it; the test images were never used for model selection.

| Protocol | Data | Reset | Used in |
| --- | --- | --- | --- |
| Main | 50,000 training and 10,000 validation images; 10,000 test images | before each image | sections 3.1–3.3: main accuracies, baselines, uncoupled array at $\sigma = 0$, key noise cells |
| Reduced | first 20,000 training images (4,000 for validation); 10,000 test images | before each image | sections 3.4–3.6: coupling sweep, $C_0$ and noise grid, dead band |
| Switching statistics | first 1,024 test images (time-step test) or 256 (dead-band | before each image | section 3.6: number and timing of switches |

| Protocol | Data | Reset | Used in |
| --- | --- | --- | --- |
| | test); no readout | | |
| Array dynamics | 200 or 1,000 test images, or three blocks of 1,000; no readout | before each image | section 3.5 and Appendix D: effective dimension, correlations, switching front, stability, energy |
| Time-varying input | scalar input; 200 discarded steps, 3,000 training steps (20% for validation), 1,000 test steps | none | Appendix C: memory and temporal tasks |

To isolate the effect of the heat flow between neighbors, we removed it ($S_{couple}=0$) while keeping the heat loss to the substrate at its default value, $S_{env}=0.92\,S_{th}$; we call this the uncoupled array. Setting $c=0$ in $S_{env}=S_{th}(1-4c)$ would instead raise $S_{env}$ to $S_{th}$ and cool every device more strongly, so that the effects of coupling and cooling could not be separated. The uncoupled array was simulated at $\sigma=0$ and $\sigma=2\times10^{-4}$ in the reduced protocol, and at $\sigma=0$ in the main protocol. In addition, the coupling strength was varied over $c=0, 0.005, 0.01, 0.02, 0.03$ and $0.04$ at $\sigma=0$ in the reduced protocol, again with $S_{env}$ fixed.

To test whether the trade-off survives device-to-device variation, we gave every neuristor its own fixed parameters, drawn once for the whole array. $T_c$ was shifted by a Gaussian number with a standard deviation of 1 K (moderate) or 2 K (strong), and $R_a$ and $R_m$ were multiplied by independent log-normal factors with a standard deviation of 0.1 or 0.2 in the logarithm. Each level was simulated with and without coupling (reduced protocol, $\sigma = 0$), and the moderate level with coupling also with a second random pattern.

To test the trade-off on a second dataset, the coupling control ($c = 0$ and $c = 0.02$, reduced protocol, $\sigma = 0$) was repeated on Kuzushiji-MNIST [55], a set of 28 × 28 images of handwritten cursive Japanese characters in ten classes. The images were colored and converted to input voltages as in section 2.2. The two image tasks were the character class and a binary split of the classes (class index below five), in place of the digit and the parity. The same control was repeated on Colored MNIST with two further random assignments of colors to images.

To relate noise robustness to the charging time of the neuristor, the capacitance $C_0$ was scaled by 0.5, 1.0 and 1.5, which changes the predicted charging time $\tau_{el}=C_0(R_0 \| R_{ins})$, with $R_{ins}=51.8$ kΩ the device resistance at $T_{base}$, to 0.71, 1.42 and 2.12 μs. Only $C_0$ was varied, and each value was simulated at $\sigma=0$, $2\times10^{-4}$ and $3\times10^{-4}$ in the reduced protocol. The key cells, $C_0\times0.5$ at $\sigma=0$ and $3\times10^{-4}$ and $C_0\times1.0$ at $3\times10^{-4}$, were repeated in the main protocol. In addition, in the main protocol, the reservoir at the default $C_0$ and $\sigma=2\times10^{-4}$ was simulated with three independent noise realizations, and the mean and standard deviation over them are reported.

Because the noise statistics depend on $\Delta t$ (section 2.3), the switching of $C_0 \times 0.5$ and $C_0 \times 1.0$ was also simulated with $\Delta t = 5$ ns, with $\sigma$ rescaled as in section 2.3 ($\sigma_{\mathrm{eq}}$ between 0 and $3 \times 10^{-4}$; first 1,024 test images, switching statistics only). To test whether the suppression of switching by noise comes from the reversal rule of the hysteresis model (Appendix A), the noisy simulations were repeated with a dead band in this rule: a reversal was accepted only after the device temperature had moved back by 0.05 K (or 0.2 K) from its last extreme. This test used the first 256 test images ($C_0 \times 1.0$, $\Delta t = 10$ and 5 ns) and, for the accuracy, the reduced protocol with $C_0 \times 0.5$, 1.0 and 1.5 at $\sigma = 2 \times 10^{-4}$ and $3 \times 10^{-4}$.

To identify the origin of the sub-threshold response (section 3.2), the first 2 μs were also simulated with the device temperature held at $T_{base}$. The resistance then stays constant, and every feature is exactly proportional to the input voltage. This control was run in double precision: in single precision, rounding errors make the otherwise identical features of this linear model differ slightly, and a readout with very weak regularization can exploit these differences. All other simulations were run in single precision. For the full model over the same 2 μs, single and double precision gave the same accuracies to within 0.1 percentage points.

Several analyses describe the array dynamics without a readout ($\sigma = 0$). The effective dimension of the states is the participation ratio $\mathrm{PR} = (\Sigma\lambda)^2/\Sigma\lambda^2$ of the eigenvalues $\lambda$ of the covariance of the standardized features, computed over three blocks of 1,000 test images. The neighbor correlation is the Pearson correlation between the 20-bin current traces of nearest neighbors within one image, averaged over all neighbor pairs. The spatial correlation is the Pearson correlation, across images, between the maximum currents of two neuristors at a given distance, after the mean of each color has been removed. The switching front is measured from the time of the first switch of background neuristors as a function of their distance from the nearest ink pixel (first 1,000 test images). To test the stability of the response, two copies of the array receive the same image, and the temperature of every device in one copy is shifted by a Gaussian number with a standard deviation of 1 mK at $t = 0$ or $t = 3$ μs (200 test images). To characterize the switching front, we also simulated a chain of 60 neuristors and the 2D array with a lowered $V_{\mathrm{min}}$ for the first 50 test images ($\sigma = 0$, 20 μs; section 3.5).

## 3 Results

Unless stated otherwise, all results below were obtained for the coupled array ($c = 0.02$) with the default capacitance ($C_0 \times 1.0$), $\Delta t = 10$ ns, in the ideal, noise-free case ($\sigma = 0$), with the main protocol and the ridge readout. Accuracies are reported on the 10,000-image test set.

### 3.1 Multi-task performance and comparison with baselines

From one shared set of 15,680 reservoir features, the three ridge readouts reach test accuracies of 91.38% for the digit, 81.48% for the color and 93.43% for the parity (Fig. 2). The linear readout of the raw input voltages reaches only 85.00%, 22.32% and 88.99%. The raw input contains all the color information: the nearest-color rule of section 2.2 reaches 100%, and a ridge readout of the voltage histogram 99.76%, whereas a ridge readout of the 20 largest input voltages reaches only 20.62%. A linear readout can thus use the amplitude only when it is expanded into features that respond to different voltage ranges.

To test whether this improvement comes only from the higher feature dimension, the reservoir was compared with random tanh features of the same dimension. With their hyperparameters selected on validation, these features reach higher accuracies than the reservoir on the spatial tasks (digit 95.22 ± 0.09%, parity 96.47 ± 0.07%; mean ± standard deviation over five random seeds). For the color, however, they reach only 48.46 ± 0.29%, i.e. 33.0 percentage points below the reservoir. Even the configuration selected for the color alone reaches only 49.70 ± 0.21%. The color gain is not a consequence of the feature dimension alone. The per-pixel sigmoid baseline, which has the same locality and the same dimension as the reservoir but lacks dynamics and coupling, reaches 95.74% for the color but only 87.15% for the digit and 89.71% for the parity. Relative to this baseline, the reservoir gains 4.2 and 3.7 percentage points on the spatial tasks and loses 14.3 points on the color (section 3.4). The random features are better on the spatial tasks because each of them combines all 784 pixels, whereas each neuristor responds only to its own pixel and, through the coupling, to nearby ones. A physical array has this locality by construction. The per-pixel sigmoids, which share it, are therefore the fair reference for what the dynamics add, and against them the array gains on both spatial tasks.

Reading the array as binary spike events, as in [43], loses part of this information. With the same ridge readout, the spike features reach 85.9% digit, 78.9% color and 89.1% parity accuracy without coupling, and 84.9%, 78.0% and 88.7% with coupling (reduced protocol), whereas the analog current features reach 86.0%, 94.0% and 89.2%, and 90.2%, 79.0% and 92.6%. Without coupling, the spikes lose 15 points of color accuracy, which the sub-threshold current carries; with coupling, they lose the gain in spatial accuracy.

With the default noise strength of the model [43], $\sigma = 2 \times 10^{-4}$, the accuracies decrease to 87.37 ± 0.28%, 78.19 ± 0.47% and 90.00 ± 0.26% (three noise realizations), still above the raw input; most of this loss comes from the reversal rule of the hysteresis model (section 3.6).

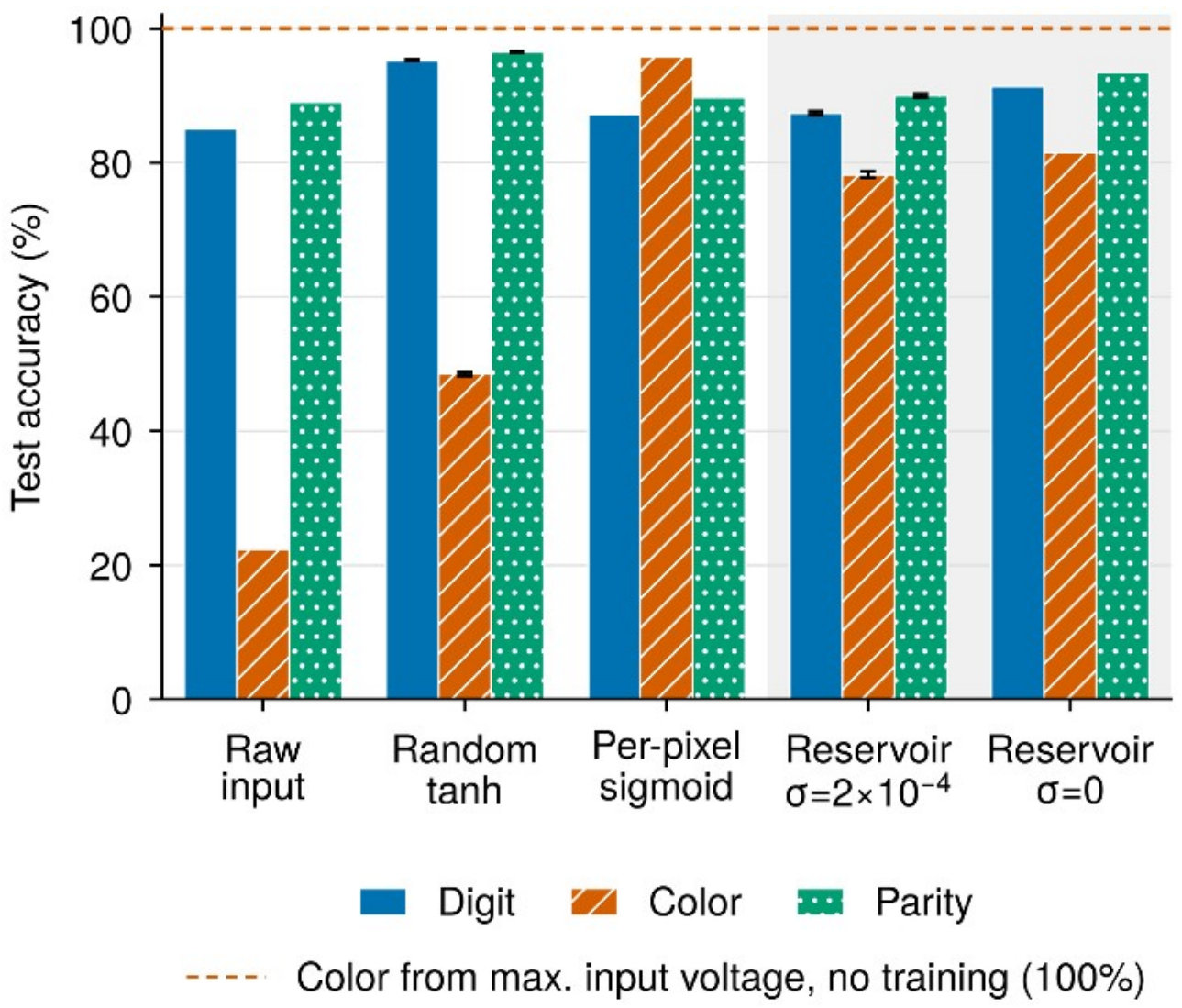

**Figure 2.** Reservoir compared with baseline feature sets. Test accuracy (10,000 images) for the digit, color and parity tasks. All feature sets use the same dataset (60,000 training images) and the same standardized ridge readout, with the regularization strength chosen separately for each task on a 10,000-image validation split. Raw input: the 784 input voltages. Random tanh: 15,680 random Gaussian projections of the input passed through tanh (input gain g = 4, bias standard deviation s = 4, selected on validation); bars show the mean and error bars the standard deviation over five random seeds. Per-pixel sigmoid: 20 sigmoids per pixel with thresholds at the quantiles of the ink-pixel voltages and slope parameter w = 2.5 mV (selected on validation; 15,680 features), i.e. the same locality and dimension as the reservoir but without dynamics or coupling. Reservoir: features of the $VO_2$ array at $\sigma = 0$ and at the default noise strength $\sigma = 2 \times 10^{-4}$; for $\sigma = 2 \times 10^{-4}$, bars show the mean and error bars the standard deviation over three noise realizations. The raw input, the per-pixel sigmoids and the noise-free reservoir are deterministic. Shading marks the reservoir. Dashed line: color read from the largest input voltage by a fixed rule without training (100%; section 2.2). Noisy results use the published reversal rule of the hysteresis model (section 3.6).

### 3.2 Two-stage temporal emergence of task information

To follow how task information accumulates during the 10-μs response, the readouts were also trained on the features of restricted time windows, each window with its own readout (section 2.4). These windows describe the transient response to one static image, not memory of earlier inputs. Cumulative windows ¿, with $t_{end}=1,2,3,4,6$ and 10 μs, show how much information has accumulated up to $t_{end}$ (Fig. 3(a)). Sliding windows of 1 μs, each made of two adjacent bins and centered between 0.5 and 9.5 μs, show the information present within each time interval (Fig. 3(b)). Both views show that the information emerges in two stages, separated by the onset of switching.

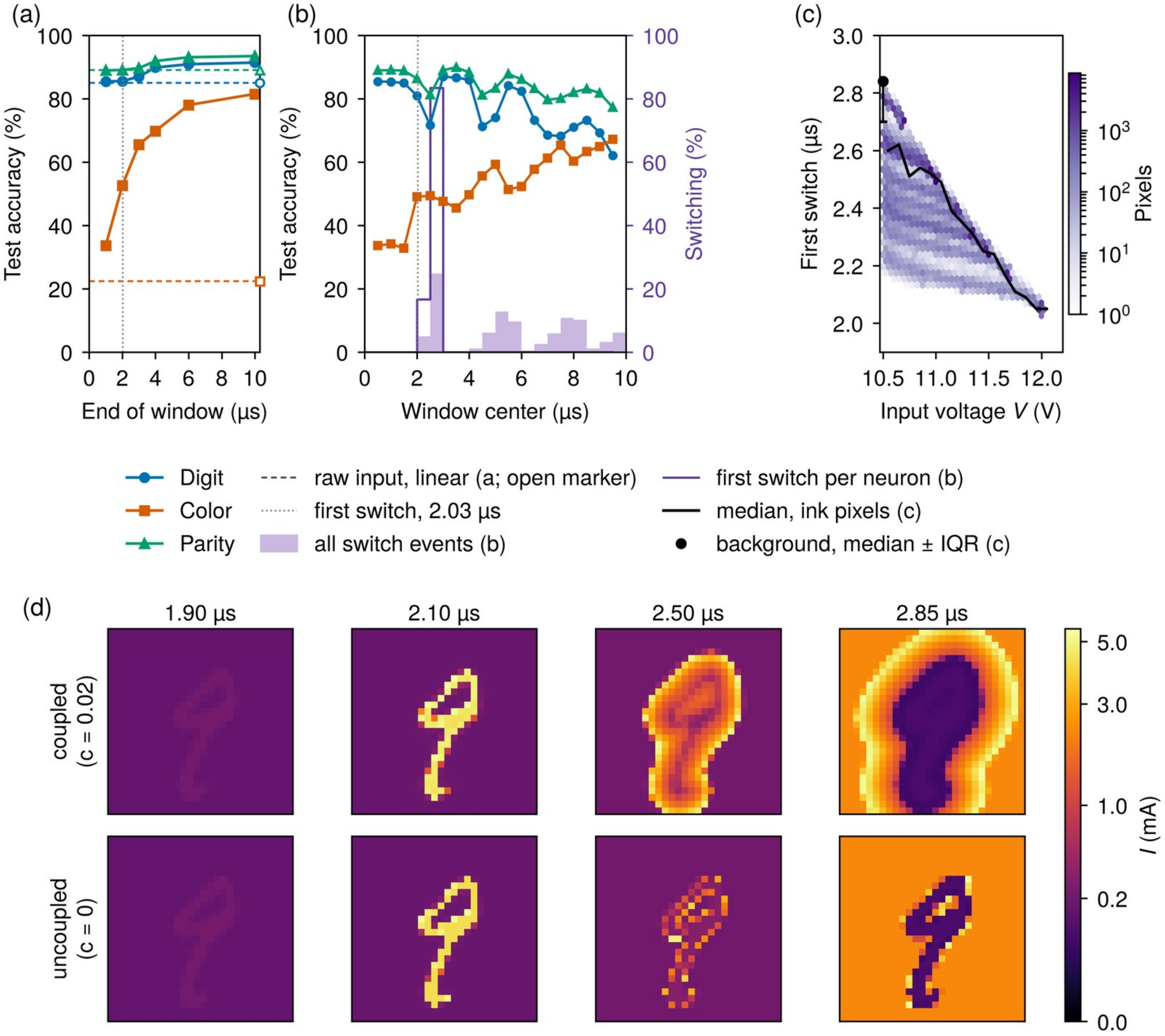

**Figure 3.** Two-stage emergence of task information ($\sigma = 0$). (a) Test accuracy using only the features of the cumulative time window $[0, t_{\text{end}})$ (60,000 training images, ridge readout). Dashed lines: linear readout of the raw input, the reference level for each task. Dotted line: earliest switching event; no neuristor switches earlier in any test image. (b) Test accuracy for 1-µs sliding windows (two adjacent bins) against the window center. Right axis (first 1,000 test images), light bars: share of all switching events in each 0.5-µs bin. Dark purple line: share of neuristors whose first switch falls in that bin. (c) Time of the first switch against input voltage for ink pixels (all neuristors of the first 1,000 test images; shading, number of pixels, log scale). Line: median per voltage interval; neuristors with a higher input voltage switch earlier. Dot and bar: background pixels (10.5 V), median and interquartile range. (d) Current through every neuristor of one test image (index 78, digit 9, Yellow) at four instants, with thermal coupling (top row, $c = 0.02$) and without it (bottom row; heat flow between neighbors removed, heat loss to the substrate unchanged): before any switching (1.90 µs; the ink is visible only through the sub-threshold current), as the ink pixels switch (2.10 µs), and later (2.50 and 2.85 µs). With coupling, switching spreads from the ink into the background as a front; without coupling, the ink switches less synchronously and all background pixels switch together at the same instant. The color scale is compressed (power 0.35) to show both sub-threshold and switching currents. A switch is counted when the device resistance falls below 20% of its initial value.

We count a switch when the device resistance falls below 20% of its initial value, $R < 0.2\,R(t=0) = 10.4$ kΩ, and denote the time of the first switch of a neuristor by $t_{first}$. In none of the 10,000 test images does any neuristor switch before 2.03 µs. In this first, sub-threshold stage, the spatial tasks remain at the level of the raw input: the cumulative window ¿ µs reaches 85.54% for the digit and 89.04% for the parity, close to the raw input (section 3.1). The color, however, already reaches 52.54%, compared with 22.32% for the linear readout of the raw input. The sub-threshold response thus makes part of the amplitude information usable by the linear readout.

To find the origin of this gain, the sub-threshold response was simulated again, this time with the device temperature held at $T_{base}$ (section 2.6). In this case the resistance is constant, every feature is proportional to the input voltage, and the color accuracy falls to the level of the raw input (22.30%), although the feature dimension is unchanged. With heating, the device temperature rises before the first switch by a median of 6.1 K for ink pixels and 5.3 K for background pixels (peak rise within the first 2 µs; median over all pixels of the 10,000 test images), which lowers the resistance in an input-dependent way. The color gain in the sub-threshold stage thus arises from Joule heating of the device and the temperature dependence of its resistance.

The second stage begins with switching. Neuristors with a higher input voltage switch earlier (Fig. 3(c)). Over the ink pixels ($p > 0$), the Pearson correlation coefficient between the input voltage and $t_{first}$ is $r = -0.81$. The median $t_{first}$ is 2.40 µs for ink pixels and 2.84 µs for background pixels ($p = 0$); both statistics were computed over the first 1,000 test images. All first switches occur between 2.0 and 3.0 µs (Fig. 3(b)). Fig. 3(d) (top row) shows this sequence for one test image. At 1.90 µs, before any switching, the digit is visible only through the sub-threshold current. At 2.10 µs the ink pixels switch, and switching then spreads from the ink into the background. In the sliding windows, the color accuracy jumps with the onset of switching and keeps increasing in later windows (Fig. 3(b)); in the cumulative windows, it reaches its full-response value (section 3.1) at 10 µs.

Unlike the color, the digit and parity accuracies of single windows do not change monotonically (Fig. 3(b)). They drop in the windows that cover the rising part of a switching wave (light bars in Fig. 3(b)) and partly recover in the windows that cover its decay. In a rising part, some neuristors of a region have switched and others have not yet, so the features likely depend on small differences in timing. This is an observation, not a tested mechanism.

### 3.3 Color errors and the readout

The color errors are concentrated in the two near-equal-luminance pairs, Red/DkGreen and Green/Orange (section 2.2; Fig. 4(a)). With the ridge readout, these four colors reach only 54–58% accuracy, compared with 97–100% for the other six, and 82.2% of all color errors are confusions within these two pairs. The colors that fail are exactly those with the smallest voltage gap. This suggests that the coupled array resolves input amplitudes only down to a limit between the 9.35-mV gap within the pairs and the smallest gap of 51 mV between the other colors. With ten colors, we cannot narrow this range further.

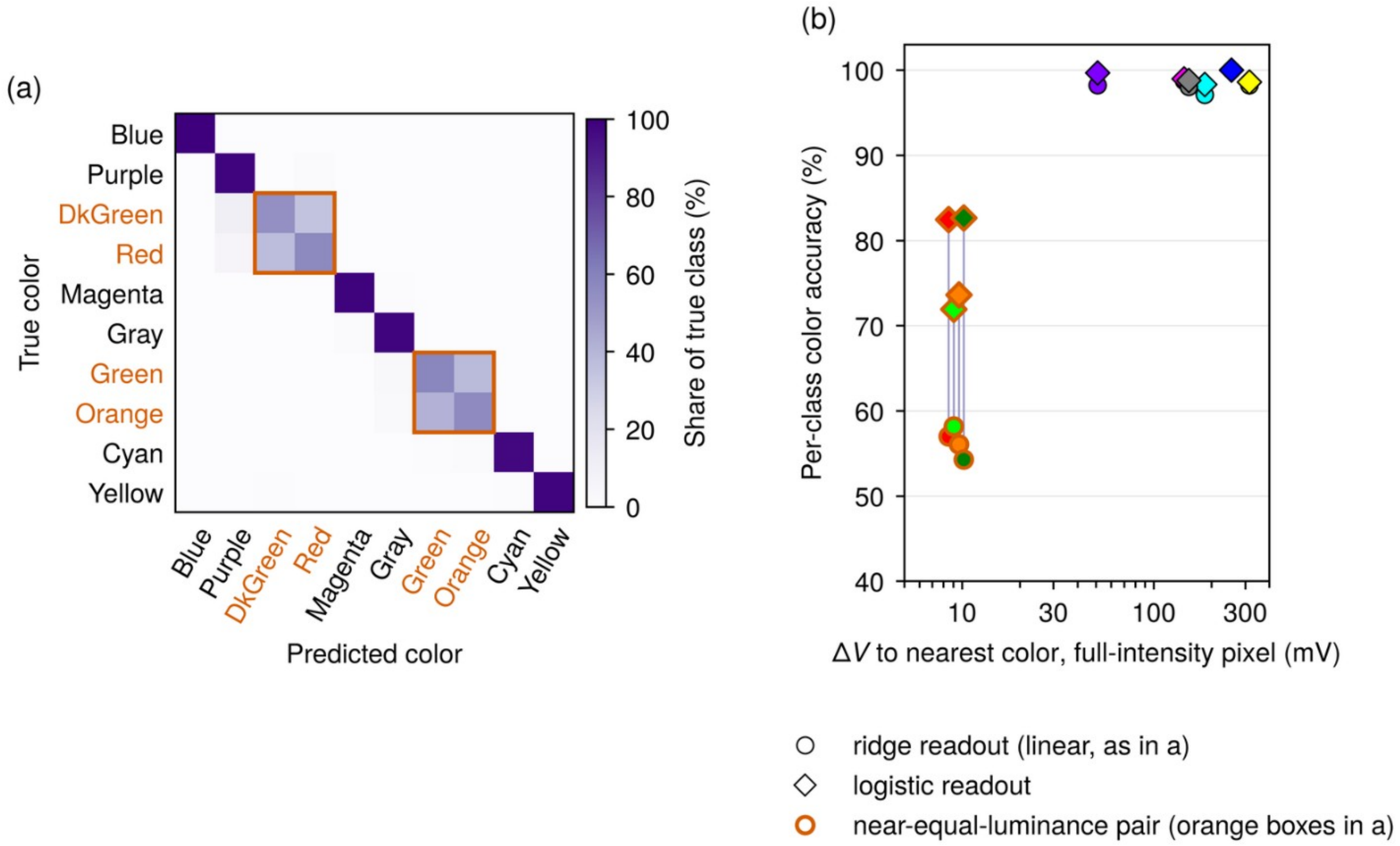

**Figure 4.** Color errors and input-amplitude resolution ($\sigma = 0$, 60,000 training images). (a) Confusion matrix of the ridge color readout, normalized by true class, with the colors ordered by luminance. Boxes mark the two pairs separated by 9.35 mV at full pixel intensity; most color errors fall inside them. (b) Accuracy of each color against the voltage gap to its nearest color (full-intensity pixel). Circles: ridge readout, as in (a). Diamonds: multinomial logistic readout on the same features (higher overall accuracy than the ridge readout). Orange outlines mark the pair colors. Colors with identical gaps are shifted horizontally for visibility only. With the logistic readout, the pair colors improve, but most of the remaining errors still fall within the two pairs.

With a multinomial logistic readout (section 2.4) on the same features, the color accuracy increases to 90.45%, and that of the pair colors to 72–83% (Fig. 4(b)). The ridge readout extracts only part of the color information contained in the reservoir features; nevertheless, 89.3% of the remaining errors still fall within these two pairs. With the same logistic readout, the raw input reaches 37.87% and the per-pixel sigmoid baseline 97.90%: a static per-pixel nonlinear expansion is thus sufficient to make the color accessible, more so than the coupled reservoir. Whether the pair failure originates in the single-device dynamics or in the thermal coupling is tested in section 3.4.

### 3.4 Thermal coupling trades color for spatial accuracy

The coupling experiments used the reduced protocol (section 2.4). Removing the heat flow between neighbors (the uncoupled array) lowers the digit and parity accuracies by 4.2 and 3.4 percentage points, respectively, but raises the color accuracy by 15.05 points, to 94.04% (Fig. 5(a)). These differences are much larger than the 95% confidence interval of a difference (about ±0.9 points at these accuracies). With increasing coupling strength, this trade grows up to the default $c = 0.02$; beyond it, the spatial gain saturates while the color accuracy decreases slightly further (77.54% at $c = 0.04$). Selection on the validation split gives the same result. The best coupling is $c = 0$ for the color (validation accuracy 92.83%), and any $c \geq 0.02$ for the spatial tasks, where the validation accuracies at $c = 0.02$, 0.03 and 0.04 differ by at most 0.22 percentage points. The pair colors, which fail in the coupled array, are resolved without coupling (80–95%, compared with 37–59%; Fig. 5(d)). At $\sigma = 0$, the pair colors thus fail because of the thermal coupling. The same results form a trade-off curve (Fig. 5(b)): each change of $c$ moves the array along this curve, whereas half or 1.5 times the capacitance at $c = 0.02$ leaves it at almost the same point.

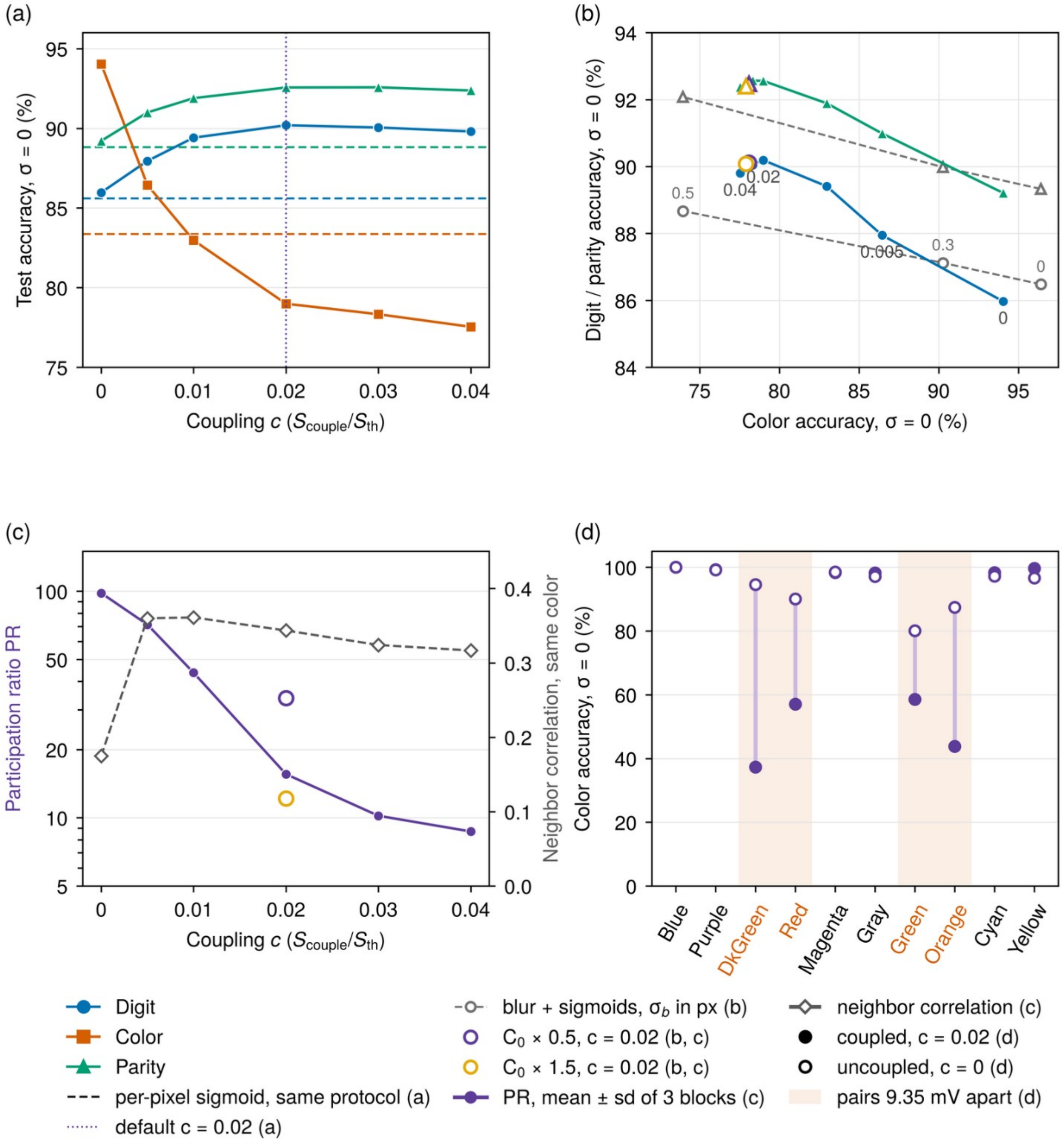

**Figure 5.** Thermal coupling trades color for spatial accuracy. Only the heat flow between neighbors is varied, $S_{\text{couple}} = c\,S_{\text{th}}$; the heat loss of each device to the substrate is kept at its default value for every $c$, so that an isolated device has the same dynamics as a coupled one whose neighbors are at its temperature. $C_0 \times 1.0$, reduced protocol (20,000 training images, 4,000 of them for validation; ridge readout; 10,000 test images). (a) Test accuracy against the coupling strength $c$ without noise; dotted line, the default $c = 0.02$ used in all other figures; dashed lines, the per-pixel sigmoid baseline with fixed hyperparameters ($\theta$ evenly spaced, w = 42.5 mV) in the same protocol. (b) Digit (circles) and parity (triangles) accuracy against color accuracy, $\sigma = 0$, for every $c$ (labels: values of $c$); open symbols, $C_0 \times 0.5$ and $\times\,1.5$ at $c = 0.02$; gray open circles, Gaussian blur of the input followed by per-pixel sigmoids (labels: blur width $\sigma_b$ in pixels), same protocol; dashed lines only guide the eye. (c) Effective dimension of the states (participation ratio PR, left axis, log scale; mean ± standard deviation over three blocks of 1,000 test images) and correlation between the responses of neighboring neuristors to images of one color (right axis) against $c$, $\sigma = 0$; open circles, PR for $C_0 \times 0.5$ and $\times\,1.5$. (d) Accuracy of each color at $\sigma = 0$ with (filled) and without (open) coupling, with the colors in order of luminance; shading marks the two pairs separated by 9.35 mV at full pixel intensity.

Compared with the per-pixel sigmoid baseline, which has the same locality and dimension, the uncoupled array in the main protocol reaches about the same accuracy on all three tasks with the ridge readout, with differences within the confidence interval of a difference (section 2.4): digit 86.87% against 87.15%, parity 89.34% against 89.71%, and color 96.24% against 95.74%. With the logistic readout, the color accuracy is 96.11% against 97.90%. The uncoupled array thus behaves like a well-tuned per-pixel nonlinear expansion of the input, and the coupling converts part of its color accuracy into spatial accuracy. Without coupling, the ridge and logistic readouts reach the same color accuracy, that is, the ridge readout already extracts the color information; with coupling, part of it is extracted only by the logistic readout.

The trade-off does not require identical devices. With moderate device-to-device variation, the coupled array reaches 90.5%, 76.5% and 92.8% for the digit, color and parity, and the uncoupled array 86.1%, 94.2% and 89.2%. The coupling thus still gains 4.4 and 3.6 points on the spatial tasks and costs 17.6 points on the color. A second random pattern changes the coupled accuracies by at most 0.3 points. With strong variation, the gains are 3.5 and 2.6 points and the cost 21.2 points. Compared with identical devices, the spatial accuracies change by at most 0.7 points, and the color accuracy of the coupled array falls by 2.5 and 4.2 points. Without coupling, strong variation leaves 12% of the neuristors that never switch, against 0.4% with coupling, consistent with the switching front (section 3.5): the heat of switching neighbors also makes the weaker devices switch.

The trade-off also appears on a second set of handwritten images. On Colored Kuzushiji-MNIST, the coupling raises the class accuracy from 60.4% to 66.3% and the accuracy of the binary split from 70.5% to 74.1%, and it lowers the color accuracy from 84.6% to 75.4%. The gains are similar to those on MNIST (5.9 and 3.6 against 4.2 and 3.4 points), and the cost is smaller (9.2 against 15.1 points). Without coupling, the color accuracy is lower than on MNIST (84.6% against 94.0%); the per-pixel sigmoids with fixed hyperparameters show a similar drop (77.2% against 83.4%), so the amplitude is harder to read from these images for both feature sets.

The trade-off does not depend on the random assignment of colors to images. With two further assignments, the coupling raises the digit accuracy by 4.1 and 3.7 points and the parity accuracy by 3.2 and 3.6 points, and it lowers the color accuracy by 13.9 and 14.3 points (reduced protocol; 4.2, 3.4 and 15.1 points for the original assignment).

Linear local mixing of the input reproduces the direction of the trade-off. Smoothing the input with a Gaussian kernel before the per-pixel sigmoids also raises the spatial accuracies and lowers the color accuracy (Fig. 5(b)). At c = 0.005 the array lies close to the curve of the smoothed baseline. At c = 0.02, however, it is better on two tasks at once. Against the baseline at $\sigma_b = 0.5$ pixel, it reaches 90.2% against 88.7% for the digit and 79.0% against 74.0% for the color, with a similar parity accuracy (92.6% and 92.1%; reduced protocol). The color accuracy of the array also changes little above c = 0.02 (77.5% at c = 0.04), whereas wider smoothing lowers it below 45%. This advantage at stronger coupling is consistent with the switching front described in section 3.5.

### 3.5 Collective switching and stability of the response

To see how the coupling changes the reservoir states, we measured their effective dimension PR (section 2.6). Without coupling, PR = 98 ± 3. It falls with every increase of $c$, to 15.6 ± 0.4 at $c = 0.02$ and 8.7 ± 0.1 at $c = 0.04$ (Fig. 5(c)). In the same range, the correlation between the current traces of neighboring neuristors within one image rises from 0.910 to 0.958. The coupled array responds more collectively, with fewer independent directions, and as $c$ grows, the color accuracy falls together with PR. PR alone, however, does not set the color accuracy: with half the capacitance, PR is twice as large (34), but the color accuracy is almost unchanged (78.1%). A weak coupling ($c = 0.005$) doubles the correlation between the responses of neighboring neuristors to images of one color, from 0.17 to 0.36, and this is where the digit and parity accuracies gain most. A stronger coupling does not raise this correlation further, and the spatial accuracies saturate.

In the example image of Fig. 3(d), the coupling also shapes the switching in space: with coupling, switching spreads from the ink into the background as a front (top row), whereas without coupling all background pixels switch together at 2.84 μs (bottom row). This spread is not simple heat conduction. In the linear, steady-state limit, a neighbor receives 2% of the temperature rise of a heated neuristor at $c = 0.02$, and a neuristor two pixels away 0.04%; the thermal length is $\ell = (S_{\text{couple}}/S_{\text{env}})^{1/2} \approx 0.15$ pixel. Yet over 1,000 test images, background neuristors one to four pixels from the ink switch 300, 190, 110 and 30 ns earlier than the far background (medians), and the front moves at about 75 ns per pixel. The switching therefore travels as a front and reaches about four pixels (median; quartiles 2 and 4), about 25 times $\ell$. This is consistent with a relay, as in an excitable medium [59]: each switching neuristor releases a pulse of Joule heat that can make its neighbor, already close to its threshold, switch earlier. The front stops where the far background switches on its own (2.84 μs).

To test whether the front is a property of the coupled devices rather than of the images, we simulated a chain of 60 neuristors. The first one receives 12.2 V and all others a background voltage $V_{\text{b}}$. Below $V_{\text{b}}^{*} = 9.52$ V, an isolated neuristor does not switch within 20 μs. With coupling, a front started by the first neuristor still crosses the whole chain: down to $V_{\text{b}} = 9.38$ V at $c = 0.005$, 8.92 V at $c = 0.02$ and at least 8.52 V for $c \geq 0.04$ (Fig. 6(a)). At lower $V_b$, the front stops after a few devices or does not start. The time per device falls with the coupling, approximately as $c^{-1/2}$ (fitted exponent −0.48; Fig. 6(b)). In the 2D array at the default $V_{min}$ = 10.5 V, the front reaches farther as $c$ grows. At four pixels from the ink, it switches none of the background pixels at $c$ = 0.01, 37% at $c$ = 0.02 and 59% at $c$ = 0.04 (Fig. 6(c)). When $V_{min}$ is lowered to 9.32 V, below $V_b^*$, the background no longer switches on its own. At $c$ = 0.02 the front then switches 94–97% of the background pixels up to ten pixels from the ink. At the default operating point, the reach of the front is therefore set by the self-switching of the background, not by a failure of propagation.

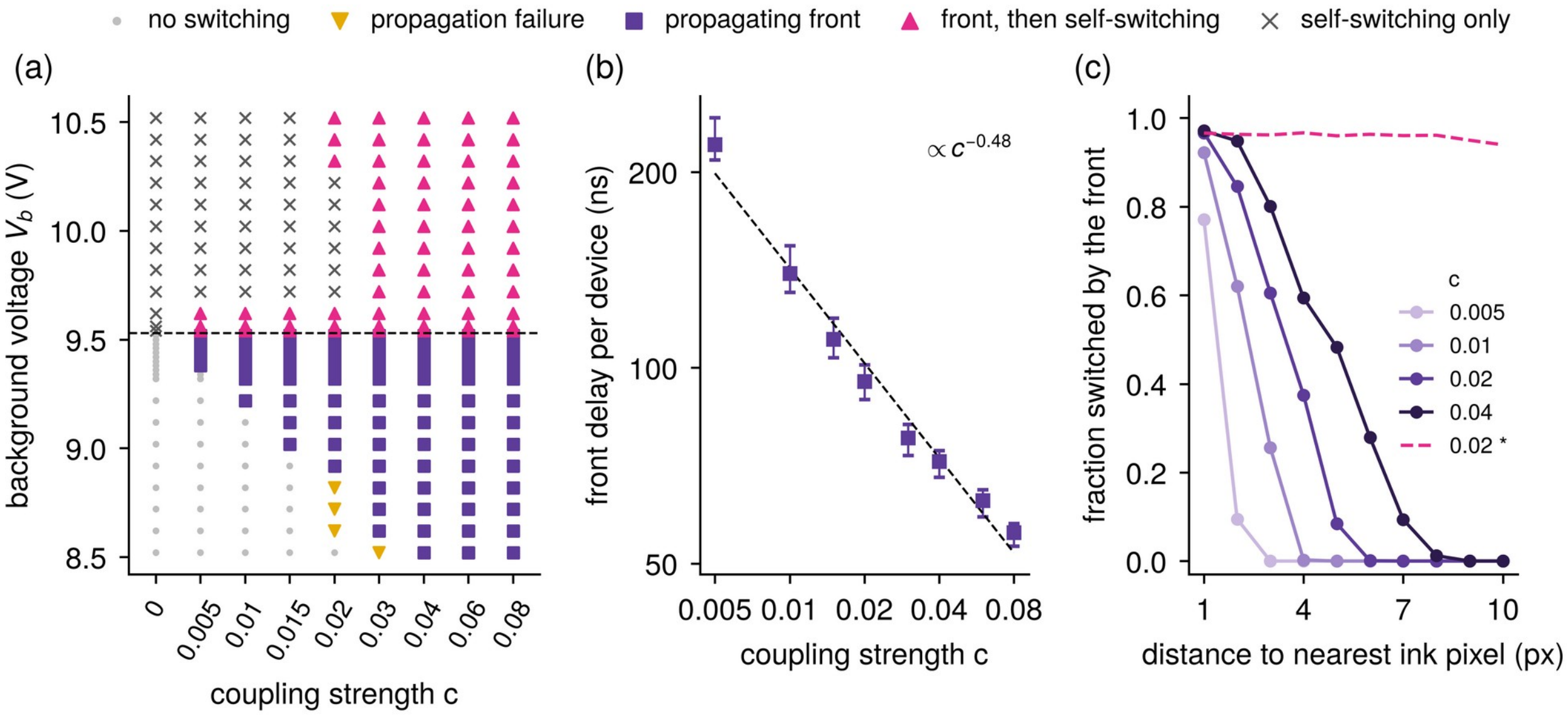

**Figure 6.** Propagation of the switching front ($\sigma$ = 0, $C_0$ × 1.0, 20 μs). (a) Regime diagram of a chain of 60 neuristors. The first neuristor receives 12.2 V and all others the background voltage $V_b$; dashed line, $V_b^*$ = 9.52 V, below which an isolated neuristor does not switch. A neuristor counts as switched by the front if it switches at least 50 ns earlier than an isolated neuristor at the same voltage. (b) Time per device of fronts that cross the chain at 9.30 V ≤ $V_b$ ≤ 9.52 V against $c$ (median; bars, range); dashed line, power-law fit. (c) Fraction of background pixels of the 2D array switched by the front against the distance to the nearest ink pixel (first 50 test images); solid lines, $V_{min}$ = 10.5 V; dashed line, $V_{min}$ = 9.32 V at $c$ = 0.02.

To test the stability of the response directly, we ran two copies of the array with the same image and shifted the temperature of every device in one copy by a random 1 mK (200 test images, $\sigma$ = 0). A shift at $t$ = 0, before any switching, decays within about 60 ns, and the features of the two copies differ by less than $10^{-5}$ of their norm. A shift at 3 μs, while the devices oscillate, neither grows nor decays: the temperature difference stays near 1–3 mK until the end of the response, and no neuristor changes its number of switches. A small shift during switching therefore persists without growing, as expected for a shift of the phase of an oscillator. This neutral phase stability is consistent with the slow loss of the initial state in Fig. C.1(b). The smallest color signal is much larger: raising the input of the ink pixels by 9.35 mV, the gap within the pair colors, moves the features by 3.5% without coupling and by 7.6% at $c$ = 0.02, 70 to 700 times more than a 1-mK shift. The pair colors therefore do not fail because the coupled array is insensitive to their difference; the result is consistent with this difference being mixed with the shape of the digit, so that a linear readout cannot separate it.

### 3.6 Noise, charging time and the hysteresis model

These experiments also used the reduced protocol. Without noise, the three values of $C_0$ give nearly the same accuracy (within 1.1 percentage points; Fig. 7(a)), although the number of switching events per neuristor decreases threefold from $C_0 \times 0.5$ to $C_0 \times 1.5$ (Fig. 7(b)) and the first switch is delayed linearly with $\tau_{el}$ (Fig. 7(c)). The number of switching events does not set the noise-free accuracy.

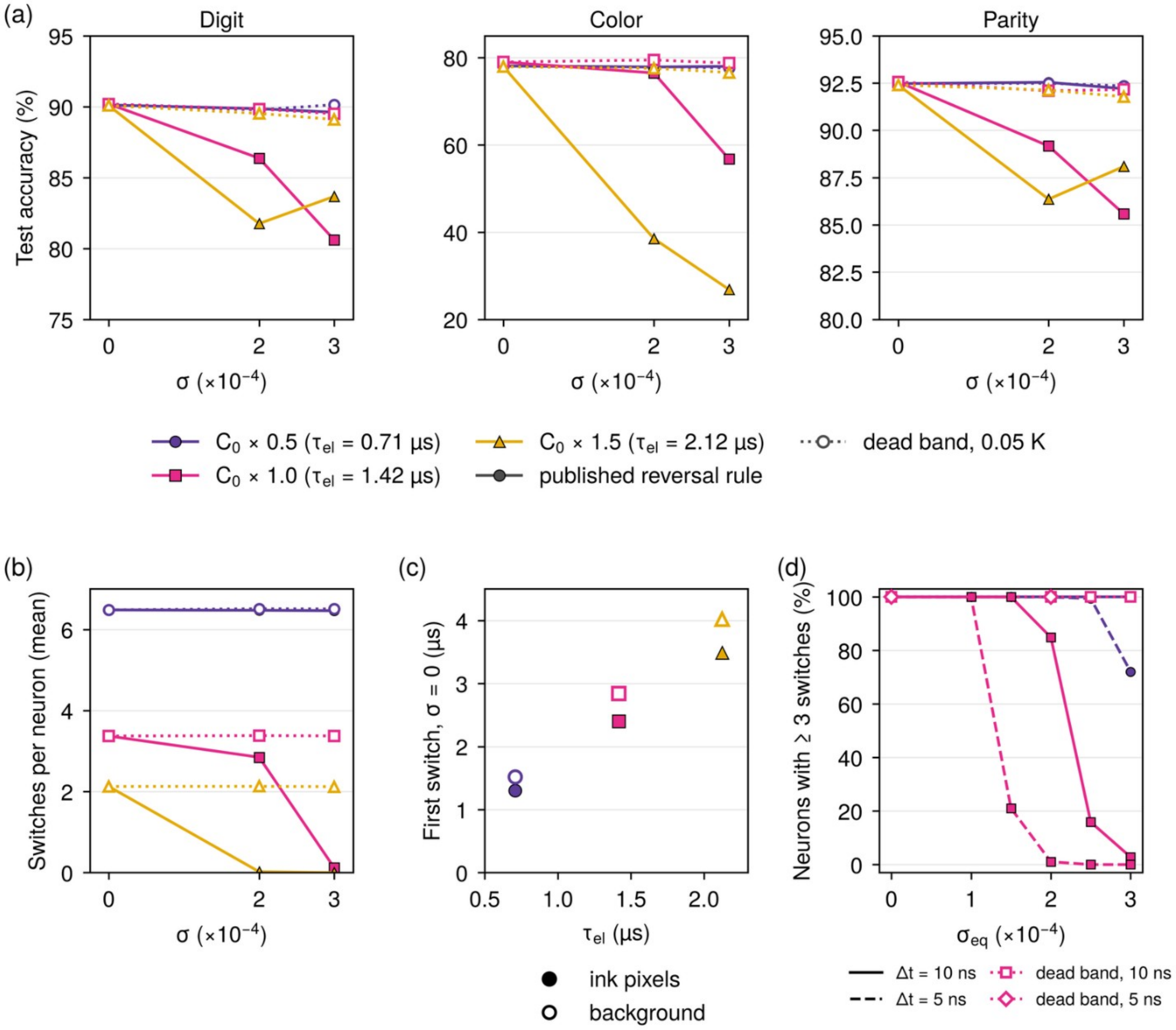

**Figure 7.** Noise, charging time and the hysteresis model. Reservoirs of the coupled array ($c = 0.02$) with the capacitance $C_0$ of the neuristor circuit scaled by 0.5, 1.0 and 1.5 (predicted charging times $\tau_{el}$ = 0.71, 1.42 and 2.12 µs), trained in the reduced protocol (20,000 training images, 4,000 of them for validation; ridge readout; 10,000 test images); accuracies are lower than the 60,000-image values in Figure 2. The noise strength $\sigma$ is given in simulation units; $\sigma = 2 \times 10^{-4}$ is the default of [43]. (a) Test accuracy against $\sigma$; solid lines, filled symbols: published reversal rule; dotted lines, open symbols: dead band of 0.05 K (section 2.6). (b) Mean number of switches per neuristor (test set), same symbols. (c) Median time of the first switch at $\sigma = 0$ against $\tau_{el}$ for ink (filled) and background (open) pixels. (d) Share of neuristors with at least three switches against noise for $C_0 \times 1.0$ and $C_0 \times 0.5$, at time steps $\Delta t = 10$ ns (solid) and 5 ns (dashed); the noise strength is rescaled as $\sigma_eq \sqrt{(10\ \text{ns}/\Delta t)}$ so that the noise variance per unit time is fixed (first 1,024 test images, colors drawn independently from the same palette); dotted lines, open symbols: dead band, $C_0 \times 1.0$, first 256 test images.

With the published reversal rule, noise suppresses switching, and accuracy is lost on all three tasks (Fig. 7(a), (b)). For $C_0 \times 1.0$, switching nearly stops at $\sigma = 3 \times 10^{-4}$, and the color accuracy falls from 78.99% to 56.76%, whereas $C_0 \times 0.5$ keeps switching and retains 77.99%. The suppression also depends on the time step (Fig. 7(d)). For $C_0 \times 1.0$, it sets in between $\sigma_{eq} = 2.0$ and $2.5 \times 10^{-4}$ at $\Delta t = 10$ ns, but already between 1.0 and $1.5 \times 10^{-4}$ at $\Delta t = 5$ ns, although the noise power per unit time is the same.

Thermal noise would be expected to trigger switching earlier, not to stop it. The cause is the reversal rule of the hysteresis model (Appendix A). Every sign change of the temperature change of a device starts a new minor branch, and with white noise this happens in almost every step. On these branches, $F(T)$ changes little with temperature, so the device does not run away to the metallic state. In a test on 256 test images ($C_0 \times 1.0$), all neuristors that never switch at $\sigma_{eq} = 2 \times 10^{-4}$ reach temperatures above $T_c$, and 94% of them pass 336.9 K, the midpoint of the heating branch, but their insulating fraction stays near 0.98. The number of reversals per microsecond rises from 0.6 without noise to 4.2 at $\sigma_{eq} = 2 \times 10^{-4}$, and to 80 at $\Delta t = 5$ ns. When a reversal is accepted only after the temperature has moved 0.05 K or 0.2 K back from its last extreme (a dead band), every neuristor switches at least three times at all noise levels and at both time steps. The mean number of switches stays within 1.5% of its noise-free value. Without noise, the dead band leaves the dynamics almost unchanged: the mean number of switches changes by 0.4% (0.05 K) and 1.3% (0.2 K), and the number of reversals stays at 0.6 per µs.

With the dead band, noise costs little accuracy (Fig. 7(a)). At $\sigma = 3 \times 10^{-4}$, $C_0 \times 1.0$ reaches 89.50%, 78.74% and 92.16% for the digit, color and parity, within 0.7 percentage points of its noise-free accuracy, compared with 80.60%, 56.76% and 85.58% with the published rule. At $\sigma = 2 \times 10^{-4}$ and $3 \times 10^{-4}$, all three capacitances lose at most 1.3 percentage points. $C_0 \times 1.5$, the value most affected by the published rule (26.86% color accuracy at $\sigma = 3 \times 10^{-4}$), reaches 89.10%, 76.59% and 91.78%, and its number of switches no longer changes with noise (Fig. 7(b)). The smaller capacitance is thus robust mainly against the reversal rule. Its faster charging makes the deterministic heating stronger, so the noise reverses the temperature less often (2.2 against 4.2 reversals per µs at $\sigma_{eq} = 2 \times 10^{-4}$).

# 4 Discussion

## 4.1 Positioning

For the image tasks, the input is static and the array is reset before each image, so the array acts as a physical extreme learning machine [50]; without a reset, its fading memory lasts only about one input (Appendix C). Zhang et al. [43] used the same array for image recognition and time-series prediction, each task on its own and read as binary spike events, whereas we read three tasks simultaneously from the analog device current. As in [28], the tasks share one response, and as in the magnetic reservoir of Lee et al. [12], different tasks require different reservoir properties; here, the thermal coupling sets the balance between the amplitude and spatial tasks (section 4.3).

## 4.2 Nonlinear response before switching

The frozen-temperature control shows that a thermal neuristor responds nonlinearly to the input amplitude before it switches. Joule heating raises the device temperature by a few kelvin, and the strong temperature dependence of the insulating resistance (equation (4)) turns this heating into a nonlinear response. Sub-threshold heating is not specific to this model: in $VO_2$ devices under a dc voltage, the device heats up before the transition [32], and this heating makes the current–voltage characteristic nonlinear below the transition [33]. A spike readout, as in [43], discards this response: without coupling, it loses 15 points of color accuracy against the analog current (section 3.1). For inputs that carry information in their amplitude, reading the device current also before the first switch is therefore useful.

## 4.3 Thermal coupling as a trade-off between amplitude and spatial information

The coupling control separates two contributions that are fully mixed in the coupled array. Without coupling, the array reduces to a per-pixel nonlinear expansion of the input: each feature depends on one pixel only, as in the per-pixel sigmoid baseline. Such an expansion encodes the amplitude well (section 3.4), but it adds little over the raw input on the spatial tasks. The coupling adds mixing between neighboring pixels, and this mixing gives the spatial gain. At weak coupling, linear smoothing of the input reproduces this mixing; at stronger coupling, the array is better on the digit and the color at once (section 3.4), consistent with a contribution of the switching front beyond linear local mixing (section 3.5). Because the input amplitude alone determines the color (section 2.2), the color accuracy of the coupled array shows how much the coupling makes the amplitude harder to read.

This spatial information comes from the heat flow between neuristors. With coupling, the temperature of each device, and with it its resistance and current, depends on the inputs of its neighbors as well as on its own. This agrees with the gain in spatial accuracy, with the lower effective dimension of the states and with the switching front (section 3.5).

The coupling strength can therefore be chosen in the design. In $VO_2$ devices, thermal coupling arises from the physical proximity of the devices on a shared substrate [41, 43], so that it can be set through the device spacing. About half of the color cost appears already at the weakest coupling, whereas the spatial gain increases up to the default value and then saturates (Fig. 5(a)). In the tasks studied here, strong coupling favors the spatial tasks, and weak coupling or isolated devices favor the amplitude-based tasks; this choice also holds when the coupling is selected on validation data (section 3.4).

A further open question is how many tasks one array can serve. Each readout is trained on its own, but all of them read the same features. What limits the number of tasks is the information in these features. Tasks that need different properties of the response, such as its amplitude and its spatial structure, are a natural way to probe this limit.

### 4.4 Readout and access to amplitude information

The ridge readout does not extract all the color information in the reservoir features. On the same features, the logistic readout gives a clearly higher color accuracy, also for the pair colors. Both readouts are linear in the features and differ only in their training objective [7, 53]. Without coupling, they reach almost the same accuracy, so the color is encoded simply enough for either readout. With coupling, a gap opens, and it is mainly the ridge readout that loses. Even the logistic readout, however, leaves the coupled array well below the uncoupled array and the per-pixel sigmoids, and most of its errors still fall within the two pairs. The order of the feature sets (uncoupled array and sigmoids first, then the coupled array, then the raw input) is the same for both readouts, so the trade-off of section 4.3 does not depend on the readout. When the information lies in the input amplitude, the choice of readout is part of the design, as is the coupling strength.

### 4.5 Noise and the hysteresis model

In the published model, the noise robustness of the array is set by the reversal rule of the hysteresis model rather than by the physics of the device. For a Brownian temperature path, the noise contribution to each step scales with $\sqrt{\Delta t}$ and the deterministic one with $\Delta t$, so as $\Delta t$ decreases almost every step reverses the sign of the temperature change. The number of reversals under this rule then grows without bound, the rule has no continuous-time limit, and its effect depends on $\Delta t$, as in Fig. 7(d). The default noise of [43] produces stationary temperature fluctuations of about 0.02 K, about 45 times the equilibrium fluctuation $\sqrt{k_B T^2/(f\,C_{th})} \approx 4 \times 10^{-4}$ K of the lumped heat capacity, with $k_B$ the Boltzmann constant. Thermal fluctuations of this capacity therefore correspond to $\sigma \approx 4 \times 10^{-6}$ K $ns^{-1}$, about fifty times below the level at which switching is suppressed, and the noise-free simulations describe this limit. Under the published rule, every noise kick starts a new minor branch and resets the history of the resistance; in a hysteresis model with return-point memory, small excursions would instead trace small closed loops. The noise thresholds reported for this model, their dependence on the time step, and the advantage of a smaller $C_0$ should therefore be read as properties of the numerical model, not of $VO_2$ devices. A model of noise in $VO_2$ neuristors needs a hysteresis rule that is robust to small, fast temperature fluctuations and a noise amplitude taken from measurements [41].

## 5 Conclusion

A simulated $28 \times 28$ array of $VO_2$ thermal neuristors can serve as one shared feature map for three tasks at once. Part of the color signal appears before any device switches, through Joule heating and the temperature dependence of the $VO_2$ resistance; later, it is also carried by the switching time.

The thermal coupling decides how the array shares its performance between the tasks. Without it, the array acts like a well-tuned per-pixel expansion of the input and reads the color well. With it, neighboring devices respond together, the effective dimension of the states drops, and switching spreads as a front that reaches beyond heat conduction. The spatial tasks gain and the color task loses, also with a logistic readout. At weak coupling, linear smoothing of the input reproduces this effect; at stronger coupling, the array is better on two tasks at once. The trade-off persists under device-to-device variation and on a second handwritten dataset.

In the published model, noise stops switching mainly through the reversal rule of the hysteresis model; with a small dead band in this rule, noise up to $\sigma = 3 \times 10^{-4}$ costs at most 1.3 percentage points of accuracy. Without a reset, the array also has a short fading memory (Appendix C). Natural next steps are a hysteresis rule that is robust to noise, a longer memory, for example from slower device dynamics, and tests of these trade-offs in fabricated arrays.

## CRediT authorship contribution statement

Mandana Roosta: Conceptualization, Methodology, Software, Validation, Formal analysis, Investigation, Data curation, Visualization, Writing – original draft, Writing – review & editing. Majid Mohseni: Conceptualization, Supervision, Project administration, Funding acquisition, Writing – review & editing. Sheng Jiang: Formal analysis, Writing – review & editing. Yaowen Liu: Formal analysis, Writing – review & editing. Milad Jalali: Formal analysis, Writing – review & editing.

## Declaration of competing interest

The authors declare that they have no known competing financial interests or personal relationships that could have appeared to influence the work reported in this paper.

## Funding

This work was supported by the Iran National Science Foundation (INSF) [project number 4038740]. The funder had no role in the study design; in the collection, analysis and interpretation of data; in the writing of the report; or in the decision to submit the article for publication.

## Data availability statement

The data that support the findings of this study are openly available at https://github.com/mandanarst19/vo2-neuristor-multitask-rc and archived at Zenodo [60]. The repository contains the simulation scripts for every experiment, all reported accuracies and diagnostics in machine-readable form, and the scripts that generate Figures 1–7, A.1 and C.1. The $VO_2$ neuristor model is that of Zhang *et al* [43] and is available from the repository given in that work. Every reported number can be regenerated with these scripts: rerunning them reproduces the noise-free accuracies to within 0.02 percentage points and the noisy results within the spread between noise realizations. The test images in Fig. 1(b) have the indices 28, 57, 291, 30, 160, 120, 21, 124, 128 and 78; Fig. 1(e) and Fig. 3(d) use image 78.

## Declaration of generative AI and AI-assisted technologies in the manuscript preparation process

During the preparation of this work, the authors used Claude (Anthropic) to improve the language, structure and readability of the text, and to help debug the simulation and plotting scripts. After using this tool, the authors reviewed and edited the content as needed and take full responsibility for the content of the published article.

## Acknowledgments

We thank Claudio Gallicchio (University of Pisa) for helpful comments on the manuscript. We acknowledge financial support from the Iran National Science Foundation (INSF) under grant number 4038740.

## Appendix A. Resistance–temperature hysteresis of the device model

Figure A.1 shows the resistance–temperature characteristic of equation (4) for a single device, obtained by driving the device temperature quasi-statically along prescribed paths, without the electrical circuit. On the major loop, the resistance follows the insulating branch at low temperature, drops across the transition, and saturates at the metallic resistance $R_{\mathrm{m}} = 1.29$ kΩ, about 40 times lower than at $T_{\mathrm{base}}$. The transition is hysteretic: the mid-transition temperatures are 336.9 K on heating and 330.7 K on cooling. When heating is reversed inside the transition (at 338 K), the resistance follows a minor branch that rejoins the major cooling branch near 326 K, and on reheating it follows the major heating branch. The substrate temperature $T_{\mathrm{base}} = 325$ K lies below the transition, on the insulating side, where $R = 51.8$ kΩ on the heating branch, on which every simulation starts, and 46.8 kΩ on the cooling branch.

On the major branches, $F(T) = ½\{1 + \tanh[\beta(\delta w/2 + T_{\mathrm{c}} - T)]\}$, with $\delta = +1$ on heating and $\delta = -1$ on cooling. When the temperature of a device changes direction at $T_{\mathrm{r}}$, where $F = F_{\mathrm{r}}$, $F$ follows a minor branch, $F(T) = ½\{1 + \tanh[\beta(\delta w/2 + T_{\mathrm{c}} - T - T_{\mathrm{pr}} P((T - T_{\mathrm{r}})/T_{\mathrm{pr}}))]\}$, with $P(x) = ½[1 - \sin(\gamma x)][1 + \tanh(\pi^2 - 2\pi x)]$ and $T_{\mathrm{pr}}$ chosen so that $F(T_{\mathrm{r}}) = F_{\mathrm{r}}$. A reversal is registered whenever the sign of the temperature change of a device differs from $\delta$. In the published code, this check is made only in steps in which the temperature of at least one device of the simulated batch changes by more than 0.01 K. In a test, this held in about 98% of the steps, both for a single image and for a batch of 500 images, so the check is in effect made in every step.

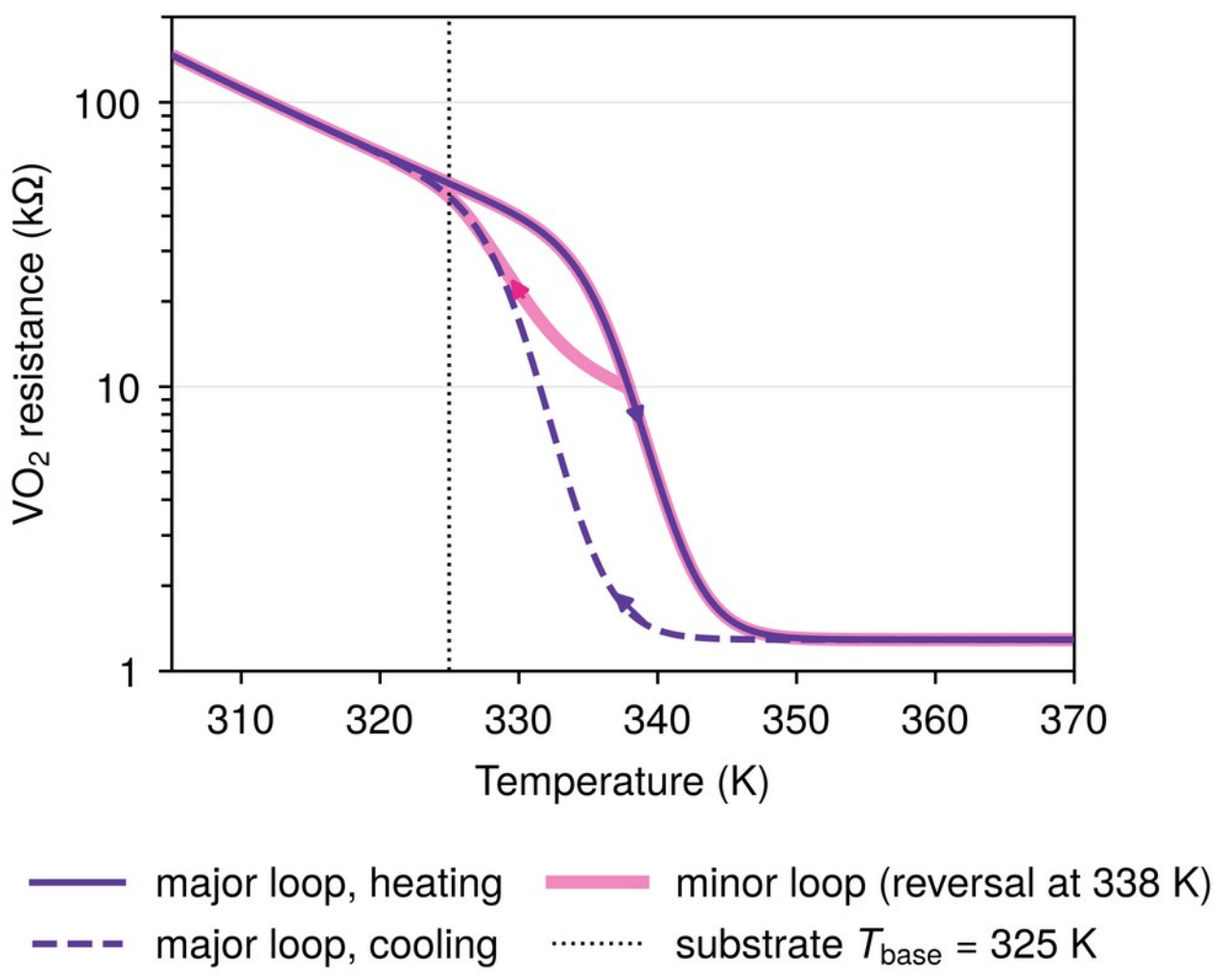

**Figure A.1.** Resistance–temperature hysteresis of the $VO_2$ device model (equation (4); [40, 52]). One device driven quasi-statically from 305 to 370 K and back (major loop), and along 305 → 338 → 315 → 370 K (minor loop). The transition occurs at a higher temperature on heating than on cooling. Dotted line: substrate temperature $T_{\mathrm{base}} = 325$ K, where $R = 51.8$ kΩ on the heating branch and 46.8 kΩ on the cooling branch.

## Appendix B. Baseline hyperparameters

The operating point of the reservoir is inherited from [43]. For a balanced comparison, the main hyperparameters of the two baselines were selected on the same validation split as the readouts. For the random features, $g \in \{0.25, 0.5, 1, 2, 4\}$ and $s \in \{0, 0.5, 1, 2, 4, 8\}$. For the sigmoids, $w \in \{2.5, 5, 10, 21.25, 42.5, 85, 170\}$ mV, with three placements of $\theta$: evenly spaced over the input-voltage range, evenly spaced over the range of full-intensity voltages, and at the quantiles of the ink-pixel voltages of the training split. We report one configuration shared by the three tasks, chosen by the mean validation accuracy, as for the reservoir. The best configuration for each task separately is given in the data repository. For the color, the best random-feature configuration lies at the edge of the grid ($g = 4$, $s = 8$), but its validation accuracy rose by at most 1.1 percentage points per doubling of $s$, so the grid was not extended further. The selected sigmoid width, 2.5 mV, is also the smallest of the grid; between 5 and 2.5 mV the validation accuracy changes by less than 0.1 point, as the sigmoids approach step functions. For the linear-blur baseline (section 2.5), $w$ was chosen for each $\sigma_b$ from 2.5, 10 and 42.5 mV; it is 2.5 mV for $\sigma_b \leq 2$ pixels, as for the per-pixel sigmoids, and 10 mV for $\sigma_b = 3$ and 4 pixels. The fixed configurations $g = 1$, $s = 1$ and evenly spaced $\theta$ with $w = 42.5$ mV are part of the grids; the latter is also used in the reduced protocol (Fig. 5(a)).

# Appendix C. Fading memory and temporal tasks

## C.1 Methods

For the image tasks, the array is reset before each image. To test whether the array itself remembers earlier inputs, we did not reset it and drove it with a time-varying input. A scalar input $u_k$, drawn uniformly from [0, 1], was held for $T_{\mathrm{step}}$ (0.5, 1 or 2 μs) and then replaced. Neuristor $i$ ($i = 1, \ldots, 784$) received $V_i = V_{\mathrm{min}} + (V_{\mathrm{max}} - V_{\mathrm{min}})\, m_i\, u_k$, with a fixed random mask $m_i$ drawn uniformly from [0, 1]. The features of each step were the maximum and mean current of every neuristor (1,568 features). After 200 discarded steps, we used 3,000 steps for training (the last 20% for validation) and 1,000 for testing, with ridge readouts as in section 2.4.

The memory function $C(d)$ is the squared correlation between $u_{k-d}$ and its reconstruction from the features of step $k$, and the memory capacity is $\mathrm{MC} = \Sigma_{d \geq 1}\, C(d)$, counting only values of at least 0.05 [30]. The same procedure with the second Legendre polynomial of $2u - 1$ measures quadratic memory [30].

We also used three standard temporal tasks at $T_{\mathrm{step}} = 2$ μs: one-step prediction of the Mackey–Glass series with the standard parameters (delay $\tau = 17$, $a = 0.2$, $b = 0.1$, $n = 10$; sampled every three time units) [56], NARMA-2 [57] and sine/square wave classification with eight samples per period [58]. The Mackey–Glass series was scaled to [0, 1]. For NARMA-2, $u_{\mathrm{k}}$ was drawn uniformly from [0, 0.5], the target was $y_{\mathrm{k+1}} = 0.4y_{\mathrm{k}} + 0.4y_{\mathrm{k}}y_{\mathrm{k-1}} + 0.6u_{\mathrm{k}}^3 + 0.1$, and the input to the array was $u_{\mathrm{k}}/0.5$. We use NARMA-2 rather than the more common NARMA-10 because the memory of the array lasts only about one input (section C.2). For sine/square, each period of eight samples was a sine or a square wave with equal probability, with values in [0, 1]. We report the normalized mean squared error (NMSE) or the error rate. As a control, the array was reset before every step. As baselines without the array, ridge readouts were trained on the current and previous inputs (a delay line of length two, matching the memory of the array), with and without their products. All runs are noise-free. The memory function and the temporal tasks of the default, reset and uncoupled arrays use three input sequences and masks (for Mackey–Glass, three segments of the series); the other conditions use one.

## C.2 Results

Without a reset, the array remembers earlier inputs (Fig. C.1(a)). We report the mean ± standard deviation over three input sequences and masks. At $T_{\mathrm{step}} = 1$ μs with the default parameters, $C(1) = 0.48 \pm 0.10$ and $\mathrm{MC} = 0.83 \pm 0.25$. With a reset, the current input is reconstructed exactly ($C(0) = 1.00$) but no earlier input is ($\mathrm{MC} = 0.00$), so the memory lies in the array itself. The memory is short: $C(d)$ falls below 0.05 after five to seven steps. This cutoff is conservative. As the floor of $C$, we use the largest value that the same readout reaches for future inputs, which are independent of the features; it is 0.002–0.011 in all runs but one, and 0.022 in that run. At $T_{\mathrm{step}} = 2$ μs, $C(1) = 0.79 \pm 0.13$ and $\mathrm{MC} = 0.93 \pm 0.30$, with a weak quadratic memory (quadratic $C(1) = 0.09 \pm 0.08$). At $T_{\mathrm{step}} = 0.5$ μs (one sequence), $\mathrm{MC} = 0.73$.

The parameters that divide performance between the image tasks also set the memory. Without coupling, even the current input is poorly reconstructed ($C(0) = 0.32 \pm 0.03$), and $C(d)$ does not fade: its mean over $d$ = 20–40 is 0.025–0.036, about ten times the floor, against at most 0.008 with coupling. Its MC of 0.57 ± 0.22 comes from this tail, not from the recent past ($C(1) = 0.01 \pm 0.01$). With half the capacitance, the memory almost disappears (MC = 0.15 ± 0.01); with 1.5 times the capacitance (one sequence), MC = 0.57.

The array forgets its initial state much more slowly than its input (Fig. C.1(b)). We drove two copies of the array with the same 400 inputs after different histories: 200 different random inputs, or a fresh initial state. For the default parameters, the relative distance between the features of the copies stays between about 0.4 and 1.1 for the first 300 inputs and then falls to about 0.1 by the 400th input. Without coupling, it decreases only slowly, from 0.95 to 0.72, and with half the capacitance it stays near 0.45. Within this time, the array does not have the echo-state property. The coupled array approaches it only after several hundred inputs. In the coupled arrays, the remaining difference carries no information about earlier inputs, since $C(d)$ is at the floor for $d \geq 20$; it is consistent with a difference in the phase of the oscillating devices. In the image tasks the array is reset before each image. In the temporal tasks every run starts from the same initial state, so the slow convergence does not affect the comparison between conditions, but the results may depend on this initial state.

The memory lowers the error in two of the three temporal tasks (Fig. C.1(c, d); mean ± standard deviation over three input sequences and masks). In NARMA-2, the NMSE falls from 0.311 ± 0.003 with a reset to 0.242 ± 0.028 without it, in all three runs. In Mackey–Glass prediction, the reset array is hardly better than the persistence forecast (0.177 against 0.188); without a reset, the NMSE is 0.118 ± 0.059, lower in two of the three runs (0.071 and 0.098) but not in the third (0.184).

The array does not beat the memory-matched baselines. A ridge readout on the current and the previous input (a linear delay line of length two) gives a lower NMSE than the array in Mackey–Glass prediction (0.035) and a slightly higher one in NARMA-2 (0.280 ± 0.013). With the products of the two inputs added, the baseline is better than the array in all three tasks (0.027, 0.143 and 6.1% error). The temporal tasks characterize the memory of the array; they do not show an advantage over a simple delay line. In the sine/square task, which needs almost no memory, the reset array is better in every run (12.2 ± 1.2% against 24.2 ± 6.3% error); here the earlier inputs seem to disturb the current sample. Without coupling, the NMSE in NARMA-2 is the highest (0.526 ± 0.007), and the error in sine/square is similar to that of the coupled array (25.4 ± 0.9%). In single runs with $c = 0.04$, $C_0 \times 0.5$ and $C_0 \times 1.5$, the error was higher than with the default parameters and the same input sequence in both tasks.

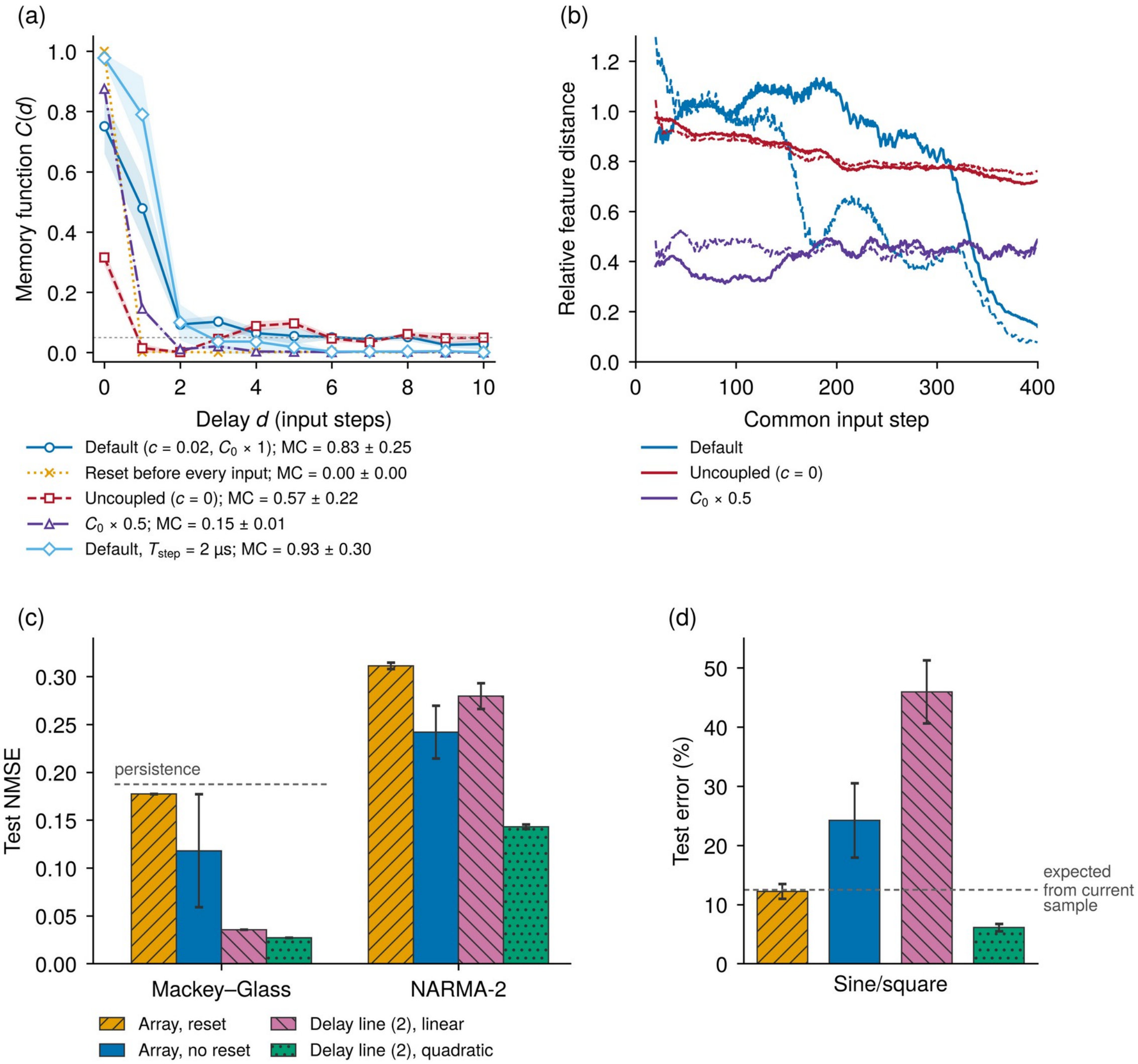

**Figure C.1.** Fading memory without reset ($\sigma = 0$). (a) Memory function $C(d)$ at $T_{\text{step}} = 1$ µs (default parameters also at 2 µs), mean ± standard deviation over three input sequences and masks; dotted line: $C = 0.05$. (b) Relative distance between the features of two copies of the array driven by the same inputs after different histories (200 different random inputs, solid; fresh initial state, dashed), $T_{\text{step}} = 1$ µs, moving average over 20 inputs. (c) Test NMSE for Mackey–Glass prediction and NARMA-2 at $T_{\text{step}} = 2$ µs, mean ± standard deviation over three input sequences and masks, for the array with and without reset and for delay lines of length two (linear and quadratic); dashed line: persistence forecast. (d) Sine/square test error for the same four cases; dashed line: error expected from the current sample alone (12.5%).

### C.3 Discussion

The memory measurements connect to the rest of this work in several ways. The coupling is needed for the memory to fade. Without it, the response depends weakly on inputs far in the past. Each isolated device probably keeps its own oscillation phase, which agrees with the neutral stability of this phase (section 3.5); the coupling, which makes neighbors more correlated (section 3.5), may remove this long dependence. The capacitance sets the length of the memory; with the smallest capacitance, almost none is left. Memory is not always useful: in the sine/square task, which needs almost none, it raised the error, in line with the trade-off between memory and nonlinearity in reservoirs [30]. Whether a reset helps therefore depends on the task, as the choice of coupling does. The array also forgets its initial state much more slowly than its input (section C.2), and we do not yet know whether this limits temporal tasks over longer times. All these runs are noise-free; the effect of noise on the memory remains to be studied.

## Appendix D. Energy

We also computed the electrical energy that the array uses for one image ($\sigma = 0$, first 1,000 test images). At the default parameters, the $VO_2$ devices dissipate $E = \int VI \, \mathrm{d}t = 14.7 \pm 0.4$ µJ per image, or 18.7 nJ per neuristor. The sources deliver 42.5 µJ; most of the rest is dissipated in the load resistors, and the energy balance of the circuit closes to within 1%. About 80% of the device energy (11.7 µJ) is used by the background pixels, which receive $V_{\mathrm{min}}$ and switch on their own (section 3.5). The coupling hardly changes the energy: from $c = 0$ to 0.04, $E$ stays between 14.5 and 14.9 µJ. The capacitance changes how the energy is divided between switches. With $C_0 \times 0.5$, the devices switch about twice as often (5,070 against 2,640 switches per image) at 3.1 instead of 5.6 nJ per switch; with $C_0 \times 1.5$, they switch less often (1,660) at 8.2 nJ per switch. Most of the energy is used late in the response. The first 2 µs, in which the color information appears through Joule heating, use 0.69 µJ (5%), and the last 5 µs use 8.5 µJ (58%). Yet the accuracies with features up to 6 µs are within 0.6 percentage points (digit, parity) and 3.5 points (color) of those of the full response (Fig. 3(a)). A shorter response, or a lower $V_{\mathrm{min}}$ at which the background does not switch, could save much of this energy; we did not test their effect on the accuracy. The absolute values follow from the parameters of the published model [43], with devices driven at about 11 V, and depend on the device size and voltage; we therefore do not compare them with other hardware.

## References

[1] D. Chen, Z. Zhou, Y. Cai, J. Qin, A. L. Katchova and L. Chen, “Artificial intelligence data centers could reach one percent of global electricity demand by 2030,” *Commun. Sustain.* **1**, 147 (2026). doi:10.1038/s44458-026-00152-5

[2] A. Sebastian, M. Le Gallo, R. Khaddam-Aljameh and E. Eleftheriou, “Memory devices and applications for in-memory computing,” *Nat. Nanotechnol.* **15**(7), 529–544 (2020). doi:10.1038/s41565-020-0655-z

[3] D. Kudithipudi et al., “Neuromorphic computing at scale,” *Nature* **637**, 801–812 (2025). doi:10.1038/s41586-024-08253-8

[4] H. Jaeger, B. Noheda and W. G. van der Wiel, “Toward a formal theory for computing machines made out of whatever physics offers,” *Nat. Commun.* **14**, 4911 (2023). doi:10.1038/s41467-023-40533-1

[5] F. Zhou and Y. Chai, “Near-sensor and in-sensor computing,” *Nat. Electron.* **3**(11), 664–671 (2020). doi:10.1038/s41928-020-00501-9

[6] H. Jaeger and H. Haas, “Harnessing nonlinearity: predicting chaotic systems and saving energy in wireless communication,” *Science* **304**, 78–80 (2004). doi:10.1126/science.1091277

[7] M. Lukoševičius and H. Jaeger, “Reservoir computing approaches to recurrent neural network training,” *Comput. Sci. Rev.* **3**(3), 127–149 (2009). doi:10.1016/j.cosrev.2009.03.005

[8] A. E. Hoerl and R. W. Kennard, “Ridge regression: biased estimation for nonorthogonal problems,” *Technometrics* **12**(1), 55–67 (1970). doi:10.1080/00401706.1970.10488634

[9] G. Tanaka, T. Yamane, J. B. Héroux, R. Nakane, N. Kanazawa, S. Takeda, H. Numata, D. Nakano and A. Hirose, “Recent advances in physical reservoir computing: A review,” *Neural Netw.* **115**, 100–123 (2019). doi:10.1016/j.neunet.2019.03.005

[10] X. Liang, J. Tang, Y. Zhong, B. Gao, H. Qian and H. Wu, “Physical reservoir computing with emerging electronics,” *Nat. Electron.* **7**, 193–206 (2024). doi:10.1038/s41928-024-01133-z

[11] D. Wang, Y. Nie, G. Hu, H. K. Tsang and C. Huang, “Ultrafast silicon photonic reservoir computing engine delivering over 200 TOPS,” *Nat. Commun.* **15**, 10841 (2024). doi:10.1038/s41467-024-55172-3

[12] O. Lee et al., “Task-adaptive physical reservoir computing,” *Nat. Mater.* **23**, 79–87 (2024). doi:10.1038/s41563-023-01698-8

[13] J. Torrejon et al., “Neuromorphic computing with nanoscale spintronic oscillators,” *Nature* **547**, 428–431 (2017). doi:10.1038/nature23011

[14] Y. Zhong et al., “A memristor-based analogue reservoir computing system for real-time and power-efficient signal processing,” *Nat. Electron.* **5**, 672–681 (2022). doi:10.1038/s41928-022-00838-3

[15] H. Ryu and S. Kim, “Implementation of a reservoir computing system using the short-term effects of $Pt/HfO_2/TaO_x/TiN$ memristors with self-rectification,” *Chaos Solitons Fractals* **150**, 111223 (2021). doi:10.1016/j.chaos.2021.111223

[16] J. Xie, B. Liu and X. Liu, “Delay-embedded reservoir computing with single memristor for scale-efficient temporal signal processing,” *Chaos Solitons Fractals* **205**, 117842 (2026). doi:10.1016/j.chaos.2025.117842

[17] J. Wang and S. Li, “Building intelligence in the mechanical domain—harvesting the reservoir computing power in origami to achieve information perception tasks,” *Adv. Intell. Syst.* **5**(9), 2300086 (2023). doi:10.1002/aisy.202300086

[18] G. Csaba and W. Porod, “Coupled oscillators for computing: A review and perspective,” *Appl. Phys. Rev.* **7**, 011302 (2020). doi:10.1063/1.5120412

[19] M. Romera et al., “Vowel recognition with four coupled spin-torque nano-oscillators,” *Nature* **563**, 230–234 (2018). doi:10.1038/s41586-018-0632-y

[20] A. Parihar, N. Shukla, M. Jerry, S. Datta and A. Raychowdhury, “Computing with dynamical systems based on insulator-metal-transition oscillators,” *Nanophotonics* **6**(3), 601–611 (2017). doi:10.1515/nanoph-2016-0144

[21] M. Lukoševičius, H. Jaeger and B. Schrauwen, “Reservoir computing trends,” *KI – Künstliche Intelligenz* **26**(4), 365–371 (2012). doi:10.1007/s13218-012-0204-5

[22] B. J. Giron Castro, C. Peucheret, D. Zibar and F. Da Ros, “Multi-task photonic reservoir computing: wavelength division multiplexing for parallel computing with a silicon microring resonator,” *Adv. Opt. Technol.* **13**, 1471239 (2024). doi:10.3389/aot.2024.1471239

[23] A. Aadhi et al., “Scalable photonic reservoir computing for parallel machine learning tasks,” *Nat. Commun.* **17**, 1225 (2026). doi:10.1038/s41467-025-67983-z

[24] X. Guo, H. Zhou, S. Xiang, Q. Yu, Y. Zhang, Y. Han, T. Wang and Y. Hao, “Experimental demonstration of a photonic reservoir computing system based on Fabry Perot laser for multiple tasks processing,” *Nanophotonics* **13**(9), 1569–1580 (2024). doi:10.1515/nanoph-2023-0708

[25] J. Vatin, D. Rontani and M. Sciamanna, “Experimental realization of dual task processing with a photonic reservoir computer,” *APL Photonics* **5**, 086105 (2020). doi:10.1063/5.0017574

[26] D. Tran and C. Teuscher, “Multi-tasking memcapacitive networks,” *IEEE J. Emerg. Sel. Top. Circuits Syst.* **13**(1), 323–331 (2023). doi:10.1109/JETCAS.2023.3235242

[27] W. Xia, J. Zou, X. Qiu, F. Chen, B. Zhu, C. Li, D.-L. Deng and X. Li, “Configured quantum reservoir computing for multi-task machine learning,” *Sci. Bull.* **68**(20), 2321–2329 (2023). doi:10.1016/j.scib.2023.08.040

[28] D. Brunner, M. C. Soriano, C. R. Mirasso and I. Fischer, “Parallel photonic information processing at gigabyte per second data rates using transient states,” *Nat. Commun.* **4**, 1364 (2013). doi:10.1038/ncomms2368

[29] E. Ricci, F. Monzani, L. Nigro and E. Prati, “Quantum reservoir computing induced by controllable damping,” *npj Quantum Inf.* **12**, 107 (2026). doi:10.1038/s41534-026-01229-8

[30] J. Dambre, D. Verstraeten, B. Schrauwen and S. Massar, “Information processing capacity of dynamical systems,” *Sci. Rep.* **2**, 514 (2012). doi:10.1038/srep00514

[31] P. Schofield, A. Bradicich, R. M. Gurrola, Y. Zhang, T. D. Brown, M. Pharr, P. J. Shamberger and S. Banerjee, “Harnessing the metal–insulator transition of $VO_2$ in neuromorphic computing,” *Adv. Mater.* **35**(37), 2205294 (2023). doi:10.1002/adma.202205294

[32] A. Zimmers, L. Aigouy, M. Mortier, A. Sharoni, S. Wang, K. G. West, J. G. Ramirez and I. K. Schuller, “Role of thermal heating on the voltage induced insulator-metal transition in $VO_2$,” *Phys. Rev. Lett.* **110**(5), 056601 (2013). doi:10.1103/PhysRevLett.110.056601

[33] S. Singh, G. Horrocks, P. M. Marley, Z. Shi, S. Banerjee and G. Sambandamurthy, “Proliferation of metallic domains caused by inhomogeneous heating near the electrically driven transition in $VO_2$ nanobeams,” *Phys. Rev. B* **92**, 155121 (2015). doi:10.1103/PhysRevB.92.155121

[34] M. D. Pickett, G. Medeiros-Ribeiro and R. S. Williams, “A scalable neuristor built with Mott memristors,” *Nat. Mater.* **12**(2), 114–117 (2013). doi:10.1038/nmat3510

[35] W. Yi, K. K. Tsang, S. K. Lam, X. Bai, J. A. Crowell and E. A. Flores, “Biological plausibility and stochasticity in scalable $VO_2$ active memristor neurons,” *Nat. Commun.* **9**, 4661 (2018). doi:10.1038/s41467-018-07052-w

[36] J. Ying, F. Min and G. Wang, “Neuromorphic behaviors of $VO_2$ memristor-based neurons,” *Chaos Solitons Fractals* **175**, 114058 (2023). doi:10.1016/j.chaos.2023.114058

[37] S. Kumar, J. P. Strachan and R. S. Williams, “Chaotic dynamics in nanoscale $NbO_2$ Mott memristors for analogue computing,” *Nature* **548**, 318–321 (2017). doi:10.1038/nature23307

[38] G. Li, Z. Wang, Y. Chen, J.-C. Jeon and S. S. P. Parkin, “Computational elements based on coupled $VO_2$ oscillators via tunable thermal triggering,” *Nat. Commun.* **15**, 5820 (2024). doi:10.1038/s41467-024-49925-3

[39] B. Ding, B. Ding, O. Kapur, Y. Han, R. Beanland, K. Sun, C. H. de Groot and R. Huang, “A single volatile $VO_2$ memristor enabling neuromorphic perception, learning, and computing,” *Adv. Electron. Mater.* **12**(22), e70628 (2026). doi:10.1002/aelm.70628

[40] E. Qiu, Y.-H. Zhang, M. Di Ventra and I. K. Schuller, “Reconfigurable cascaded thermal neuristors for neuromorphic computing,” *Adv. Mater.* **36**(6), e2306818 (2024). doi:10.1002/adma.202306818

[41] E. Qiu, P. Salev, F. Torres, H. Navarro, R. C. Dynes and I. K. Schuller, “Stochastic transition in synchronized spiking nanooscillators,” *Proc. Natl. Acad. Sci. USA* **120**(38), e2303765120 (2023). doi:10.1073/pnas.2303765120

[42] A. Pergament, A. Velichko, M. Belyaev and V. Putrolaynen, “Electrical switching and oscillations in vanadium dioxide,” *Physica B* **536**, 239–248 (2018). doi:10.1016/j.physb.2017.10.123

[43] Y.-H. Zhang, C. Sipling, E. Qiu, I. K. Schuller and M. Di Ventra, “Collective dynamics and long-range order in thermal neuristor networks,” *Nat. Commun.* **15**, 6986 (2024). doi:10.1038/s41467-024-51254-4

[44] J. del Valle, P. Salev, Y. Kalcheim and I. K. Schuller, “A caloritronics-based Mott neuristor,” *Sci. Rep.* **10**, 4292 (2020). doi:10.1038/s41598-020-61176-y

[45] N. Semenova, X. Porte, L. Andreoli, M. Jacquot, L. Larger and D. Brunner, “Fundamental aspects of noise in analog-hardware neural networks,” *Chaos* **29**, 103128 (2019). doi:10.1063/1.5120824

[46] M. C. Soriano, S. Ortín, D. Brunner, L. Larger, C. R. Mirasso, I. Fischer and L. Pesquera, “Optoelectronic reservoir computing: tackling noise-induced performance degradation,” *Opt. Express* **21**(1), 12–20 (2013). doi:10.1364/OE.21.000012

[47] S. Cheng et al., “Inherent stochasticity during insulator–metal transition in $VO_2$,” *Proc. Natl. Acad. Sci. USA* **118**(37), e2105895118 (2021). doi:10.1073/pnas.2105895118

[48] D. J. Higham, “An algorithmic introduction to numerical simulation of stochastic differential equations,” *SIAM Rev.* **43**(3), 525–546 (2001). doi:10.1137/S0036144500378302

[49] L. Deng, “The MNIST database of handwritten digit images for machine learning research,” *IEEE Signal Process. Mag.* **29**(6), 141–142 (2012). doi:10.1109/MSP.2012.2211477

[50] S. Ortín, M. C. Soriano, L. Pesquera, D. Brunner, D. San-Martín, I. Fischer, C. R. Mirasso and J. M. Gutiérrez, “A unified framework for reservoir computing and extreme learning machines based on a single time-delayed neuron,” *Sci. Rep.* **5**, 14945 (2015). doi:10.1038/srep14945

[51] W. Cao, X. Wang, Z. Ming and J. Gao, “A review on neural networks with random weights,” *Neurocomputing* **275**, 278–287 (2018). doi:10.1016/j.neucom.2017.08.040

[52] L. A. L. de Almeida, G. S. Deep, A. M. N. Lima and H. Neff, “Modeling of the hysteretic metal-insulator transition in a vanadium dioxide infrared detector,” *Opt. Eng.* **41**(10), 2582–2588 (2002). doi:10.1117/1.1501095

[53] H. Theil, “A multinomial extension of the linear logit model,” *Int. Econ. Rev.* **10**(3), 251–259 (1969). doi:10.2307/2525642

[54] F. Pedregosa et al., “Scikit-learn: Machine learning in Python,” *J. Mach. Learn. Res.* **12**, 2825–2830 (2011). https://jmlr.org/papers/v12/pedregosa11a.html

[55] T. Clanuwat, M. Bober-Irizar, A. Kitamoto, A. Lamb, K. Yamamoto and D. Ha, “Deep learning for classical Japanese literature,” *NeurIPS 2018 Workshop on Machine Learning for Creativity and Design*, arXiv:1812.01718 (2018).

[56] M. C. Mackey and L. Glass, “Oscillation and chaos in physiological control systems,” *Science* **197**(4300), 287–289 (1977). doi:10.1126/science.267326

[57] A. F. Atiya and A. G. Parlos, “New results on recurrent network training: unifying the algorithms and accelerating convergence,” *IEEE Trans. Neural Netw.* **11**(3), 697–709 (2000). doi:10.1109/72.846741

[58] Y. Paquot, F. Duport, A. Smerieri, J. Dambre, B. Schrauwen, M. Haelterman and S. Massar, “Optoelectronic reservoir computing,” *Sci. Rep.* **2**, 287 (2012). doi:10.1038/srep00287

[59] E. Meron, “Pattern formation in excitable media,” *Phys. Rep.* **218**(1), 1–66 (1992). doi:10.1016/0370-1573(92)90098-K

[60] M. Roosta, “Thermal coupling trades amplitude for spatial information in a multi-task $VO_2$ neuristor array: scripts and data,” version v2.0 [software], *Zenodo* (2026). https://doi.org/10.5281/zenodo.25017509